\documentclass[11pt,letterpaper]{article}
\usepackage[T1]{fontenc}
\usepackage{lmodern,microtype,amsmath,amssymb,amsthm,mathtools}
\usepackage[left=1in,right=1in,top=.94in,bottom=.94in]{geometry}
\usepackage{booktabs,enumitem,placeins,needspace}
\usepackage[dvipsnames]{xcolor}
\usepackage{tcolorbox}
\usepackage[square,numbers]{natbib}
\usepackage{xurl}
\usepackage[hidelinks]{hyperref}
\providecommand{\doi}[1]{\href{https://doi.org/#1}{\nolinkurl{#1}}}
\hypersetup{pdftitle={Computing Fair and Efficient Allocations of Indivisible Chores is PPAD-Complete},pdfauthor={Nisarg Shah}}
\usepackage[nameinlink,capitalize,noabbrev]{cleveref}
\newtheorem{theorem}{Theorem}

\newtheorem{proposition}{Proposition}
\newtheorem{lemma}{Lemma}
\crefname{equation}{Equation}{Equations}
\Crefname{equation}{Equation}{Equations}
\newtcolorbox[auto counter,crefname={Open Question}{Open Questions},Crefname={Open Question}{Open Questions}]{openquestion}[1][]{
  title={Open Question~\thetcbcounter},
  colback=MidnightBlue!2!white,colframe=MidnightBlue!55!black,
  colbacktitle=MidnightBlue!7!white,coltitle=black,fonttitle=\bfseries,
  boxrule=.45pt,titlerule=.3pt,arc=1.5pt,
  left=9pt,right=9pt,top=5pt,bottom=5pt,toptitle=3pt,bottomtitle=3pt,
  before skip=9pt,after skip=9pt,#1
}
\renewcommand{\le}{\leqslant}
\renewcommand{\ge}{\geqslant}

\newcommand{\ppad}{\ensuremath{\mathsf{PPAD}}}
\newcommand{\pure}{\textsc{Pure-Circuit}}
\newcommand{\nor}{\textsc{Nor}}
\newcommand{\purify}{\textsc{Purify}}
\newcommand{\clip}{\Pi}
\setlist{leftmargin=1.6em,topsep=4pt,itemsep=3pt}
\allowdisplaybreaks[1]
\makeatletter
\let\@date\@empty
\renewcommand{\@maketitle}{\begin{center}\vspace*{.4em}{\LARGE\@title\par}\vspace{.8em}{\large\normalfont\begin{tabular}[t]{c}\@author\end{tabular}\par}\end{center}\vspace{.5em}}
\makeatother
\title{Computing Fair and Efficient Allocations of\\Indivisible Chores is PPAD-Complete}
\author{Nisarg Shah\\University of Toronto}
\begin{document}
\maketitle

\begin{abstract}
We prove that computing an allocation of indivisible chores that is envy-free up to one chore (EF1) and fractionally Pareto optimal (fPO) is \ppad-complete for additive costs. Hardness holds even when each agent has at most three distinct costs, and it persists when any fixed number of deletions and inverse-polynomial errors in both fairness and efficiency are allowed. On the algorithmic side, we compute in strongly polynomial time allocations that are $3$-approximately EF1 and $2$-approximately fPO, as well as allocations that are $2$-approximately EF1 and $3$-approximately Pareto optimal. With exact fPO, for every integer $k\ge2$ we compute in polynomial time an allocation in which each agent is $k/(k-1)$-approximately EF1 or envy-free up to $k$ chores. Finally, we consider goods with copies, which interpolate between goods and chores. For $n$ agents, computing an EF1 and fPO allocation is \ppad-complete when every good has between $n^\alpha$ and $n-1$ copies, for any fixed $\alpha\in(0,1)$, whereas a $5/4$-approximately EF1 and fPO allocation can be computed in polynomial time.
\end{abstract}
\begin{quote}\small\raggedright\noindent
\textbf{Disclosure:} These results were generated by \mbox{GPT-6.3 Astra}. This manuscript is almost entirely AI generated. We will upload a human readable version in some time.
\end{quote}

\section{Introduction}\label{sec:results}

Suppose that a set of chores must be divided among agents who disagree about how costly the chores are. One way to make the allocation efficient is to assign each agent a positive weight and give each chore to an agent minimizing its weighted cost. This guarantees fractional Pareto optimality (fPO), which rules out a Pareto improvement even if we could divide the chores. Can we choose the weights and break ties so that, after setting aside her most costly chore, each agent weakly prefers her own bundle to every other bundle?

For additive costs, \citet{MaharaChores} proved that such an allocation always exists, and \citet{BKV18} had proved the same for goods, where the deleted good is taken from the envied bundle. For goods, such an allocation can be computed in strongly polynomial time \citep{Goods26}. We show that for chores the problem is \ppad-complete, and we study how far fairness or efficiency must be relaxed to obtain polynomial-time algorithms. We also consider goods with several copies of each type, a model that connects the two problems by taking the complement of each bundle.

\subsection{Hardness for chores}

We write EF1 for envy-freeness up to one item and EF$k$ for the variant allowing up to $k$ deletions. For chores, $\alpha$-EF$k$ requires that each agent's cost after deleting her $k$ most costly chores be at most $\alpha$ times her cost for any other bundle. For $\beta>1$, we say an allocation is $\beta$-fPO if no fractional reallocation reduces every agent's cost to strictly less than $1/\beta$ of her current cost. The notion of $\beta$-PO is defined in the same way, with only integral reallocations.

\begin{theorem}\label{thm:main}
Computing an EF1 and fPO allocation of indivisible chores with additive costs is \ppad-complete.
\end{theorem}

The hardness is robust (\Cref{prop:robust}). For every fixed integer $k\ge1$, it remains \ppad-hard to compute an allocation that is $(1+1/n)$-EF$k$ and $(1+n^{-4})$-fPO, even if each agent has at most three distinct costs, all positive integers bounded by a polynomial in $n$. In particular, a fully polynomial-time approximation scheme for EF1 with fPO would put every problem in \ppad{} in polynomial time. Hardness also persists when, for a fixed $\varepsilon\in(0,1/3)$, up to $n^{1-\varepsilon}$ chores may be deleted and each agent has at most four distinct costs (\Cref{prop:many}), and when, for a fixed integer $c\ge1$, the costs of all agents for each chore agree up to a factor of $1+n^{-c}$ (\Cref{prop:near}).

Hardness is our main contribution to \Cref{thm:main}. Membership in \ppad{} follows from results of the addendum \citep{BalancedAddendum} to \citet{CSV26} for allocations with common lower and upper bounds on bundle sizes, by taking these bounds to be $0$ and $m$. Their fairness condition reduces to EF1 for chores. These results also give an EF1 and fPO allocation in $(nm)^{O(n)}\operatorname{poly}(B)$ time, where $B$ is the input bit length. Membership and a strongly polynomial algorithm for every fixed number of agents also follow from results on IXEF1 and fPO allocations of mixed manna \citep{Frontier26}, since IXEF1 implies EF1 when all items are chores.

In \Cref{sec:membership} we give a direct proof of membership that also covers unequal entitlements, by adapting the existence argument of \citet{MaharaChores} and reducing to Sperner's problem. \emph{Weighted EF1} for chores~\citep{WZZ25,SHY24} requires that, after deleting her most costly chore, each agent's cost divided by her entitlement be at most her cost for any other bundle divided by its owner's entitlement. For arbitrary positive rational entitlements, computing a weighted EF1 and fPO allocation belongs to \ppad{}, even if we also ask for prices that certify both properties (\Cref{thm:weighted-chores}). Since hardness holds already for equal entitlements, both versions of this problem are \ppad-complete.

\paragraph{Techniques.} The prices that certify fPO need not reveal themselves through EF1, since an agent may be paid little for work that every other agent finds expensive, and then nobody envies her. We reduce from \pure{} \citep{DFHM24} and encode the circuit in the weights that support the allocation, with a group of agents for each variable and an additional reference group. A chore contested by two agents tests whether the ratio of their weights exceeds a threshold, and making a group more competitive can only increase the work it wins in such tests. Different gates may require opposite responses to the same variable, so we add to the workload prescribed for each group the difference between its coordinate and the mean coordinate. This makes all workloads monotone in the relevant differences of coordinates, and the added term cancels when two workloads are compared at their supporting weights. Comparison agents, one for each threshold on a fine grid, turn ordinary envy comparisons into such comparisons of workloads. With three costs per agent, every group compares itself only with the reference group, whose members hold private reserves of work that the other groups can evaluate cheaply. Part of the reserve may leave the reference group, possibly far more than the information encoded by a gate. Counting the reserve together with the private work of all other groups is accurate enough to establish one direction of each comparison, and this direction then excludes the transfers that obstruct the reverse one.

\paragraph{Divisible chores and mixed manna.} For divisible chores, an allocation that is envy-free, Pareto optimal and in the core from equal division can be computed in strongly polynomial time~\citep{Divisible26}. In an indivisible \emph{mixed manna}, the same item can be a good to one agent and a chore to another. We show in \Cref{sec:mixed} that computing an fPO allocation satisfying EF$[1,1]$~\citep{SHS23}, which permits deleting at most one item from each of the two bundles in a comparison, is \ppad-complete. Our membership proof combines techniques of \citet{CSV26} and \citet{Frontier26}, who establish membership for equal entitlements, and covers arbitrary positive rational entitlements.

\subsection{Approximation for chores}

A chore that is very costly for everyone may account for almost all of its owner's cost. For fairness the owner can delete it. For efficiency it matters a great deal whether an alternative allocation can split it among many agents. The algorithms of \Cref{thm:trade} exploit this distinction.

\Needspace{9\baselineskip}
\begin{theorem}\label{thm:trade}
For indivisible chores with nonnegative additive costs, each of the following guarantees can be achieved in strongly polynomial time for every fixed rational $\varepsilon$ in the indicated range.
\begin{center}
\begin{tabular}{@{}lll@{}}
\toprule
Range & Fairness & Efficiency\\
\midrule
$0<\varepsilon\le1$ & $(1+2/\varepsilon)$-EF1 & $(1+\varepsilon)$-fPO\\
$1/2<\varepsilon\le1$ & $(1+1/\varepsilon)$-EF1 & $(2+\varepsilon)$-PO\\
\bottomrule
\end{tabular}
\end{center}
\end{theorem}

Taking $\varepsilon=1$ gives $3$-EF1 and $2$-fPO, or $2$-EF1 and $3$-PO. Equating the two factors in the second row gives $\varepsilon=(\sqrt5-1)/2$ and a common factor of $(3+\sqrt5)/2\approx2.618$. Although this value of $\varepsilon$ is irrational, \Cref{sec:compression} shows that the common factor is attained. The first row admits the slightly better efficiency factor $1+(1-1/n)\varepsilon$. For $\varepsilon\le1/2$, the second row is dominated by the first with parameter $2\varepsilon$.

\paragraph{Techniques.} Both algorithms start with an earning-restricted equilibrium \citep{GMQ25}, in which the payment for completing a chore is capped even if its price is much higher. We round the payments and then reassign a set of expensive chores. For PO, agents with little remaining work choose one expensive chore each, and the last chore chosen certifies efficiency. For fPO, we reassign the expensive chores by a matching that minimizes the product of costs, and use the dual weights of the matching to bound the cost of every fractional alternative. Both arguments leave enough slack to compress the costs before computing the equilibrium, which makes the algorithms strongly polynomial.

\paragraph{Keeping exact fPO.}
Reassigning expensive chores destroys the supporting weights. If we insist on exact fPO, we obtain a guarantee that combines a multiplicative factor with additional deletions. For $n\ge2$ agents and every integer $k\ge1$, define
\[
 \alpha_{n,k}=1+\frac{n-2}{(k-1)(n-1)+2}.
\]
Thus $\alpha_{n,1}=n/2$, $\alpha_{n,2}=2-3/(n+1)$, and $\alpha_{n,k}\le k/(k-1)$ for every $k\ge2$.

\begin{theorem}\label{thm:alternative}
For $n\ge2$ agents and every integer $k\ge1$, one can compute in polynomial time an fPO allocation of indivisible chores with additive costs in which each agent is $\alpha_{n,k}$-EF1 toward all other agents or EF$k$ toward all other agents.
\end{theorem}

The deletion budget $k$ may be part of the input. In particular, every agent is $\alpha_{n,k}$-EF$k$, and for $k=1$ the allocation is $n/2$-EF1. The factor in this implied $\alpha_{n,k}$-EF$k$ guarantee is asymptotically best possible for rounding an arbitrary earning-restricted equilibrium on its supported edges when the earning requirements and limits are fixed before the costs are seen (\Cref{prop:caps}).

\subsection{Goods with copies}

Suppose that there are $m$ types of goods, type $g$ has $k_g$ identical copies, each agent receives at most one copy of each type, and agent $i$ has a nonnegative rational value $v_{ig}$ for a copy of type $g$. EF1 and fPO are defined as for goods, and fractional allocations give each agent at most one unit of each type (\Cref{sec:copies}). With one copy of each type, EF1 and fPO allocations can be computed in strongly polynomial time \citep{Goods26}, and with $n$ copies every agent receives everything.

\begin{theorem}\label{thm:copies}
Let $0<\alpha<1$ be fixed, and let $k(n)$ be a polynomial-time computable integer function with $n^\alpha\le k(n)\le n-1$ for all sufficiently large $n$. Computing a complete EF1 and fPO allocation of goods with copies in which every type has $k(n)$ copies is \ppad-complete.
\end{theorem}

Membership holds for arbitrary multiplicities, and hardness holds even when the values of all agents for each type agree up to a factor of $1+n^{-c}$, for any fixed integer $c\ge1$. With $n-1$ copies, the goods an agent misses play the role of chores \citep{GHLT23}, but EF1 for goods allows the deletion of a good common to both bundles. We make the benefit of this additional choice negligible by repeating each comparison across many large chores, and we reach smaller multiplicities by adding agents whose bundles lie between the two sizes allowed for the original agents.

\begin{theorem}\label{thm:copies-positive}
For goods with copies, arbitrary multiplicities and nonnegative additive valuations, a complete $5/4$-EF1 and fPO allocation can be computed in polynomial time. For every fixed $\delta>0$, a complete $(5/4+\delta)$-EF1 and fPO allocation can be computed in strongly polynomial time.
\end{theorem}

The algorithm extends the ceiling weights used for a single copy \citep{Goods26}. Within a type, a winner's weighted value can be much higher than the lowest winning weighted value, and we charge each winner the geometric mean of the two. The entire loss of $1/4$ comes from goods that the two compared agents have in common. With one copy of each type there are no such goods, and the ceiling computation alone gives the strongly polynomial algorithm for EF1 and fPO. With $n-1$ copies of each type, the shared goods are the reason why this approximation does not directly give a constant approximation for chores.

\subsection{Related Work}\label{sec:related}
\paragraph{Fair and efficient allocations.} For goods, maximum Nash welfare allocations, which maximize the number of agents with positive utility and, subject to this, the product of their utilities, are EF1 and Pareto optimal (PO) \citep{CKMPSW19}, and \citet{BKV18} proved that EF1 and fPO allocations exist. The strongly polynomial algorithm for goods \citep{Goods26} computes agent weights at which the goods that only one agent can receive have suitably bounded total price. For chores, \citet{MaharaChores} proved that EF1 and fPO allocations exist by combining a fixed-point argument with a discrete algorithm, extended this to weighted EF1, and computed EF1 and PO allocations in polynomial time for a fixed number of agents. Polynomial-time algorithms for chores are also known for EF1 and fPO when all costs lie in a common two-element set \citep{EPS22,GMQ22} or there are two types of chores \citep{ALRS23}, for EF1 and fPO with three agents or two distinct cost functions \citep{GMQ23},\footnote{A gap in the printed three-agent termination argument of \citet{GMQ23} is documented by \citet{Frontier26}; the three-agent guarantee is independently covered by \citet{GMQ24}.} and for weighted EF1 and fPO with three types of agents or two types of chores \citep{GMQ24}. Our hard instances use at most three costs per agent, but the sets of costs vary across agents. For additive mixed manna, EF1 and fPO can be incompatible \citep{MS26}. The complexity of computing an fPO allocation that satisfies IXEF1, which combines the IEF1 and XEF1 criteria of \citet{BV26}, or one that satisfies EF$[1,1]$ \citep{SHS23}, is asked by \citet{Frontier26}. Both relaxations of envy-freeness imply EF1 when all items are chores, so \Cref{thm:main} shows that both problems are \ppad-hard. Both problems belong to \ppad{} by the results of \citet{Frontier26}, where membership for EF$[1,1]$ is derived from \citep{CSV26}, so both are \ppad-complete. \Cref{thm:mixed} extends membership to weighted EF$[1,1]$ and, when every item is strictly liked by all agents or strictly disliked by all agents, to supported weighted price-EF$[1,1]$.

\paragraph{Rounding and reassignment.}
\citet{GMQ25} introduced earning-restricted equilibria, in which the total payment for each chore is capped, and showed by rounding them that fPO allocations that are $(n-1)$-EF1 always exist, as do fPO allocations in which each agent is $2$-EF1 or EF2; they compute such equilibria in polynomial time for a fixed number of agents. In the same work on approximate EFX, they reassign expensive chores by a minimum-cost matching and use its dual variables. \citet{Mur26} gave a fully polynomial-time approximation scheme for these equilibria with equal earning requirements that keeps their optimality conditions exact. We use this computation together with the sorted-slot rounding of \citet{ST93}, as adapted to chores by \citet{QFLLC26}. \Cref{thm:alternative} improves the factor of the per-agent alternative for two deletions and extends the alternative to every deletion budget. For \Cref{thm:trade}, we analyze the efficiency lost when reassignment moves a chore off the supported edges.

\paragraph{Other relaxations and constraints.} \citet{GM26} compute an allocation of chores that is PO and epistemic EF1, in which an agent may repartition the other agents' chores when assessing envy, in pseudopolynomial time. Under a balancedness constraint, computing an EF1 allocation that is fPO among balanced allocations is \ppad-complete \citep{CSV26}. Hardness persists, separately for goods and for chores, with a constant multiplicative error in fairness when efficiency is weakened to Pareto optimality among balanced integral allocations \citep{BalancedAddendum}. The constraint restricts both the allocations that can be returned and the alternatives against which efficiency is tested, whereas our results concern unconstrained allocations. In \Cref{thm:copies}, the constraint that each agent receives at most one copy applies separately to each type. For goods with copies, maximum Nash welfare allocations are PO and $2$-EF1 in our notation \citep{CES25,WCN26}. \citet{CES25} prove a stronger guarantee and ask whether EF1 and PO allocations always exist. The membership proof for \Cref{thm:copies} shows that EF1 and fPO allocations exist for arbitrary multiplicities.

\section{Preliminaries}\label{sec:prelim}

There is a set $N=[n]$ of agents and a set $M=[m]$ of indivisible chores, which are listed explicitly. Agent $i$ has a nonnegative rational cost $c_{ig}$ for each chore $g$ and the additive cost $c_i(S)=\sum_{g\in S}c_{ig}$ for each bundle $S$. An allocation $X=(X_1,\ldots,X_n)$ partitions the chores into bundles, and a fractional allocation $x$ satisfies $x_{ig}\ge0$ and $\sum_ix_{ig}=1$ for every chore $g$, with $c_i(x_i)=\sum_gc_{ig}x_{ig}$. For an integer $k\ge1$, write $c_i^{-k}(S)$ for the cost to agent $i$ of $S$ after deleting its $k$ most costly chores to $i$, with $c_i^{-k}(S)=0$ if $|S|\le k$. For $\alpha\ge1$, an allocation $X$ is \emph{$\alpha$-EF$k$} if $c_i^{-k}(X_i)\le\alpha c_i(X_j)$ for all agents $i,j$. We write EF$k$ for $1$-EF$k$, and EF1 is \emph{envy-freeness up to one chore}. An allocation $X$ is \emph{fractionally Pareto optimal} (fPO) if no fractional allocation $z$ satisfies $c_i(z_i)\le c_i(X_i)$ for every agent $i$, with strict inequality for at least one. For $\beta>1$, $X$ is \emph{$\beta$-fPO} if no fractional allocation $z$ satisfies $\beta c_i(z_i)<c_i(X_i)$ for every agent $i$.

An allocation $X$ is \emph{Pareto optimal} (PO), respectively \emph{$\beta$-PO}, if the condition defining fPO, respectively $\beta$-fPO, holds when $z$ ranges only over integral allocations. Thus the exact notions exclude weak improvements with at least one strict improvement, whereas the approximate notions exclude only simultaneous strict improvements by the factor $\beta$. In particular, hardness for the approximate notions also applies to stronger requirements that exclude improvements with some equalities. Every $\beta$-fPO allocation is $\beta$-PO. Both fractional efficiency tests can be implemented by linear programming; for the approximate test, maximize a common additive slack. We give the definitions for goods with copies in \Cref{sec:copies}.

\paragraph{Supporting prices.}
For positive weights $w_i$, set $p_g=\min_i w_i c_{ig}$. An allocation is \emph{supported} if every chore goes to an agent attaining this minimum. It then minimizes the positive weighted sum of costs over all fractional allocations, so it is fPO. Conversely, at an fPO allocation, the cone of possible cost decreases is a closed polyhedral cone disjoint from the unit simplex of nonnegative vectors. Strict separation gives a vector positive in all coordinates whose inner product with each feasible decrease is nonpositive. This supplies supporting weights, which can also be recovered by linear programming with the normalization $w_i\ge1$. The same argument applies whenever the fractional allocations form a polytope, with utility increases in place of cost decreases for goods. We use it for chores that several agents must perform (\Cref{sec:near}) and for goods with copies (\Cref{sec:copies}).

Write $p(S)=\sum_{g\in S}p_g$, and write $p^{-k}(S)$ for the price of $S$ after deleting its $k$ most expensive chores, with $p^{-k}(S)=0$ if $|S|\le k$. An allocation is \emph{price-EF$k$} if $p^{-k}(X_i)\le p(X_j)$ for every $i,j$. On a supported allocation, $w_i c_i^{-k}(X_i)=p^{-k}(X_i)$ and $p(X_j)\le w_i c_i(X_j)$. Thus a price guarantee implies the same guarantee for ordinary envy. Price-based relaxations of envy-freeness of this kind go back to \citet{BKV18} for goods and are used for chores by \citet{EPS22,GMQ22,GMQ25}. A chore with zero cost to some agent may be set aside and given to such an agent at the end. This preserves all fairness guarantees and exact fPO. Indeed, a fractional improvement after adding the chores back would restrict to one before adding them back. We may therefore work with positive costs in the algorithms for indivisible chores.

\paragraph{Computation.}
All items are explicitly listed, and rational numbers are encoded in binary. By strongly polynomial time we mean a number of arithmetic operations and comparisons polynomial in $n$ and $m$, with intermediate encoding lengths polynomial in the input length. We use the standard class \ppad{} of total search problems reducible to finding another source or sink in a succinctly represented directed graph of indegree and outdegree at most one, given a source \citep{Pap94}. For membership we give a reduction to Sperner's problem. For hardness we reduce from \pure{} \citep{DFHM24}.

\section{Hardness for Chores}\label{sec:hard}
We prove \Cref{thm:main}. Since an EF1 and fPO allocation is $(1+1/n)$-EF1 and $(1+n^{-4})$-fPO, hardness follows from the following proposition with $k=1$. We prove membership in \Cref{sec:membership}.

\begin{proposition}\label{prop:robust}
For every fixed integer $k\ge1$, computing a $(1+1/n)$-EF$k$ and $(1+n^{-4})$-fPO allocation of indivisible chores with additive costs is \ppad-hard, even if each agent has at most three distinct costs, all positive integers bounded by a polynomial in $n$.
\end{proposition}

In the proof we allow a slightly weaker efficiency requirement. We ask only that there be no fractional allocation $Z$ with
\begin{equation}\label{eq:weak}
       c_i(Z_i)<(1-n^{-4})c_i(X_i) \qquad\text{for every } i .
\end{equation}
Every $(1+n^{-4})$-fPO allocation satisfies this requirement, since $(1+n^{-4})(1-n^{-4})<1$.

\subsection{Overview of the reduction}

We use a group of agents for each circuit variable and an additional reference group. A group's coordinate $x_i$ will measure how competitive its members are in terms of their supporting weights. Our goal is to give the average member of group $i$ work of cost about $1+\gamma f_i(x)$, for a small parameter $\gamma$. We will design $f_i$ so that the circuit is solved once $f_i(x)-x_i$ is nearly the same for all $i$.

Consider first a comparison between groups $i$ and $j$. Introduce an agent who pays the usual cost for some work of group $i$ and a factor $1+\gamma t$ for some work of group $j$. Choose $t$ just above $x_i-x_j$, so that this agent can only receive work of group $i$. If her cost is $s$, the two envy comparisons we want are, up to small errors,
\[
             1+\gamma f_i(x)\le s,\qquad
             s\le (1+\gamma t)(1+\gamma f_j(x)).
\]
Together they bound $f_i(x)-f_j(x)$ by roughly $x_i-x_j$. We include an agent for each threshold on a fine grid so that a suitable agent is present whatever the supporting weights turn out to be. Only comparisons with the reference group will be needed.

\paragraph{The difficulty with three costs.}
Tiny chores encode a signal through their total cost. Large chores impose inequalities on the weights supporting efficiency. Ordinary agents need to distinguish their own tiny chores, other tiny chores, their own large chores, and other large chores. We merge the two costs on chores they should never receive. This leaves a problem for envy comparisons. One stray tiny chore can make a bundle appear prohibitively expensive to an observer.

We use a reference group whose members see all tiny chores as cheap. Each member has a private reserve that costs her slightly less than it costs the other members. A separate agent $Y$ sees the entire reserve at the discount. Her bundle will consist solely of reserve chores. This gives the other groups an inexpensive comparison target. In the reverse direction, the reference group observes every group directly. Only comparisons to and from this one group are needed.

\subsection{Encoding a circuit by monotone comparisons}\label{sec:circuit}
We reduce from \pure{}, which is \ppad-complete by \citet{DFHM24}. Each node is labeled $0$, $1$, or $\bot$ and is the output of exactly one gate. A \nor{} gate requires output $1$ on two zeros and $0$ if either input is one. A \purify{} gate has two outputs. At least one must be a bit, and both must equal the input when it is a bit.

Add a reference index $0$ to a nonempty circuit, and write $d$ for the resulting number of indices. We will recover $x\in[0,8]^d$ with $x_0=0$. For each $i>0$ put $y_i=x_i-2$, $z_i=\clip(y_i)$, where $\clip$ projects onto $[0,1]$. Define the affine function $Q_i$ for each output by
\[
\begin{array}{@{}ll@{}}
\toprule
\text{Output }i&Q_i(y)\\
\midrule
\nor{}\text{ on }u,v&3-4y_u-4y_v\\
\text{First output of }\purify{}\text{ on }u&4y_u-1\\
\text{Second output of }\purify{}\text{ on }u&4y_u-2\\
\bottomrule
\end{array}
\]
With $\tau=2^{-14}$, set $R_0(x)=0$ and
\[
 R_i(x)=y_i-\clip(y_i)+\tau(y_i-Q_i(y)),\qquad
 f_i(x)=32+x_i-\bar x+R_i(x)/d,\qquad
 \bar x=\frac1d\sum_j x_j.
\]
The formula for $f_i$ applies also to $i=0$. We use
\begin{equation}\label{eq:cancel}
                   f_i(x)-f_0(x)-x_i=R_i(x)/d .
\end{equation}
For $i>0$, we have $R_i(x)<-1$ for $x_i\le1/2$ and $R_i(x)>3$ for $x_i\ge 15/2$.

\begin{lemma}\label{lem:decode}
If $|R_i(x)|\le\tau/16$ for all $i$, labeling $z_i\le1/4$ by $0$, $z_i\ge3/4$ by $1$, and all other values by $\bot$ solves the circuit.
\end{lemma}
\begin{proof}
Since $|y_i-Q_i(y)|\le 60$, we have $|y_i-z_i|\le(60+1/16)\tau<1/100$. Also
\[
          \clip(Q_i(y)+R_i(x)/\tau)=\clip(y_i+(y_i-z_i)/\tau)=z_i .
\]
Thus $|z_i-\clip(Q_i(z))|\le1/16+8/100<1/4$. On two zeros the clipped \nor{} expression is one, and if either input is one it is zero. For \purify{}, both clipped expressions equal the input bit when defined. If $z_u\ge1/2$ the first expression clips to one, and if $z_u\le1/2$ the second clips to zero. This proves the claim.
\end{proof}

It remains to realize the functions $f_i$ through pairwise competitions for chores. A group must win more work as its coordinate rises relative to a competitor's. The term $x_i-\bar x$ makes all the required functions increasing in precisely these differences, even for a gate that reverses its input.

\begin{lemma}\label{lem:sum}
There are rational piecewise-linear functions $\phi_{ij}$ and constants $b_i\ge18$ such that
\[
       f_i(x)=b_i+\sum_{j\ne i}\phi_{ij}(x_i-x_j),
       \qquad \phi_{ij}(-8)=0,\qquad
       b_i+\sum_{j\ne i}\phi_{ij}(8)\le45.
\]
Slopes lie in $[1/(2d),3/d]$ and are multiples of $\tau/d$. Breakpoints are integral.
\end{lemma}
\begin{proof}
Write $t_j=x_i-x_j$, $t_i=0$. The contribution of $x_i-\bar x$ is $\sum_{j\ne i}t_j/d$. For $i>0$ substitute $y_i=t_0-2$ and $y_u=t_0-t_u-2$ in the residual. This is a sum of univariate terms. In $df_i$ each slope begins at one, the term $y_i-\clip(y_i)$ adds zero or one to the slope in $t_0$, and the affine term changes any slope by at most $9\tau$. The same slope bounds hold in row zero. Subtract the value at $-8$ from each univariate term and incorporate these values in $b_i$. At the two corners $t_j=\pm8$ for all $j\ne i$, $|t_0-2|\le10$ and the other input arguments have magnitude at most ten. Thus $|R_i|\le10+100\tau$ there. More precisely, at the lower corner $R_i\ge-10-100\tau$, and at the upper corner $R_i\le5+100\tau$. Using $|\sum_{j\ne i}t_j|=8(d-1)$ proves both endpoint bounds.
\end{proof}
\subsection{The construction}\label{sec:construct}

There are two sizes of chores. The tiny chores in a signal block measure an increment of one of the functions $\phi_{ij}$. A collector competing for this block should have a weight determined by group $j$. Large chores enforce the necessary comparisons of weights, even though the agents involved may delete these chores in their envy comparisons. The guards will provide a common upper bound on the work that an agent can take. The following choices keep the rounding and deletion errors below the spacing of the thresholds.

Fix a nonempty circuit and a positive integer $k$. Put
\[
 \Lambda=2^{40}dk,\quad \eta=\Lambda^{-1},\quad \gamma=\Lambda^{-30},\quad
 \delta=\gamma\eta,\quad \mu=\Lambda^{-32}.
\]
In particular $k\mu\le\delta$. All the powers in the construction are absolute constants. There are $G_0=\Lambda^{60}$ ordinary agents in group $A_0$ and $G_i=G=\Lambda^{40}$ in each $A_i$ with $i>0$. In addition, there are $N_{\rm g}=\Lambda^{57}$ guards, one agent $Y$, and the collectors and comparison agents specified below. We call everyone other than the members of $A_0$ and the guards a \emph{specialist}. In particular, ordinary agents of positive index are specialists.

\paragraph{Tiny chores.}
A block of mass $v$ consists of $v/\mu$ tiny chores. Each member $U$ of $A_0$ has a private block $R_U$ of mass $1+8\gamma$. Write $R$ for their union. Each other ordinary agent has a private block of mass one. Group $i$ has a common block $B_i$ of mass $\gamma G_i b_i$. Partition $[-8,8]$ into intervals $I_r$ of length $\eta$, indexed by their midpoints $r$. For $i\ne j$ make a signal block $S_{ijr}$ of mass
\[
     \gamma G_i\bigl(\phi_{ij}(r+\eta/2)-\phi_{ij}(r-\eta/2)\bigr) .
\]
Omit the blocks with $i=0$ and $r>0$, since $x_0-x_j\le0$. The private, common, and signal blocks with first index $i$ are the tiny chores of row $i$. Thus row zero includes the reserve $R$. All counts are integral. Indeed, slopes and intercepts have denominators dividing $2^{14}d$, and breakpoints are grid endpoints.

\paragraph{Collectors and comparison agents.}
For each $j,r$, make a set $C_{jr}$ of
\[
     1+10\gamma\eta\sum_{i:\ S_{ijr}\ \mathrm{present}}G_i
\]
collectors. Write $C_j=\bigcup_r C_{jr}$. For each pair $(i,j)$ with exactly one index zero, and each $t\in\{-8,-8+\eta,\ldots,8+2\eta\}$, make one comparison agent $F_{ijt}$.

\paragraph{Large chores.}
Make $kN_{\rm g}$ large chores for the guards and $h_i$ large chores of type $H_i$ for each row, where
\[
             h_0=\Lambda^{28},\qquad h_i=\Lambda^{35}\quad(i>0).
\]
All chores are listed explicitly. A large chore has nominal cost $10$ and a tiny chore has nominal cost $\mu$. The nominal cost of a bundle of tiny chores is its mass.

\paragraph{Cost table.}
Write $T(a)=\mu(1+\gamma a)$ and $L(a)=10(1+\gamma a)$. A blank entry in the last column means that the costs in the other columns cover every chore. In a row of the table each indicated cost applies to the entire stated set. For $i>0$, $P_U$ denotes the private block of $U\in A_i$.
\begin{center}
\small
\setlength{\tabcolsep}{4pt}
\renewcommand{\arraystretch}{1.23}
\begin{tabular}{@{}llll@{}}
\toprule
Agent & Tiny costs on the indicated sets & Large costs & All remaining chores \\
\midrule
$U\in A_0$ & $T(-8)$ on $R_U$, $T(0)$ on other tiny & $L(0)$ on all & \\
Guard & $T(128)$ on all tiny & $L(0)$ on all & \\
$Y$ & $T(-8)$ on $R$, $T(1)$ on other tiny & $L(64)$ on all & \\
$U\in A_i$, $i>0$ & $T(0)$ on $R,P_U,B_i,S_{ijr}$ & $L(0)$ on $H_i$ & $L(64)$ \\
$C_{jr}$ & $T(0)$ on $R$ and all $S_{ijr}$ & $L(r)$ on $H_j$ & $L(64)$ \\
$F_{0jt}$ & $T(0)$ on $R,B_0$, $T(t)$ on row $j$ & & $L(64)$ \\
$F_{i0t}$ & $T(0)$ on $B_i$, $T(t-8)$ on $R$ & & $L(64)$ \\
\bottomrule
\end{tabular}
\end{center}
The last column covers both sizes. In particular a tiny chore may cost $L(64)$ to an agent. This reuse of a large cost is essential to the bound of three. All costs are positive, and multiplying by $2\Lambda^{63}$ makes them integers.
\subsection{Recovering the weights}
Take any $(1+\delta)$-EF$k$ allocation $X$ admitting no improvement as in \Cref{eq:weak}. This includes all solutions in \Cref{prop:robust}, since $n\ge \Lambda^{60}$ gives $1+1/n\le1+\delta$. Every bundle is nonempty. Otherwise fairness would imply $m\le kn$, while the reserve alone has at least $\Lambda^{92}$ chores and $n\le2\Lambda^{60}$.

Write $s_U$ for the mass of tiny chores held by $U$, and $a_{Ug}$ for the argument of $T$ or $L$ in the cost table. We first record bounds on the size of the different groups. Let $\mathcal F$ denote all comparison agents, and $\mathcal S$ all specialists. Counting the blocks and using \Cref{lem:sum} gives
\begin{align}
 |\mathcal F|&\le40d\Lambda, & |\mathcal S|&\le2dG,\nonumber\\
 |C_0|&\le 200d \Lambda^{10}, & |C_j|&\le 100\Lambda^{30}\quad(j>0),\label{eq:counts}\\
 \sum_{j}\sum_{r>0}|C_{jr}|&\le200d^2 \Lambda^{10},&
 \sum_{g\text{ tiny},\ g\notin R}\mu&\le2dG.\nonumber
\end{align}
Row $0$ contributes to the collector counts only for negative midpoints and positive second indices. Its contribution to any single $C_j$ is at most $80\gamma G_0$. The other rows together contribute at most $160d\gamma G$ to any $C_j$. The number of large chores is at most $2kN_{\rm g}$.

For exact fPO we would have supporting weights by \Cref{sec:prelim}. The following lemma shows that the weaker efficiency test still gives a sufficiently accurate inequality on every assigned chore, including the tiny ones.

\begin{lemma}\label{lem:support}
In polynomial time one can recover positive weights $w_U$ with
\begin{equation}\label{eq:bid}
     w_Uc_U(g)\le(1+\Lambda^{-50})w_Vc_V(g)\quad(g\in X_U,\ \text{all }V).
\end{equation}
\end{lemma}
\begin{proof}
By assumption the compact convex set of fractional cost vectors is disjoint from the open lower orthant in \Cref{eq:weak}. Separation gives nonnegative weights, normalized to $\max_U w_U=1$, satisfying
\[
       \sum_g \min_U w_Uc_U(g)\ge(1-n^{-4})\sum_U w_Uc_U(X_U).
\]
They are found by linear programming, using variables bounded above by each bid on a chore and first normalizing the weights to sum to one. As $m\le2\Lambda^{92}$ and all costs are at most $11$, the sum of all excess bids over their minima is at most $22\Lambda^{-148}$. The agent with weight one holds a chore costing at least $\mu/2$. Comparing her bid to a minimum-weight bid implies $\min_U w_U\ge\mu/24$. Every minimum bid is therefore at least $\mu^2/48$. Division gives \Cref{eq:bid}.
\end{proof}

\paragraph{Normalization.}
Rescale the weights so that $\min_{U\in A_0}w_U=1$. Put $q_U=(1-w_U)/\gamma$ and $\xi=\eta/1000$. A higher $q_U$ means a more competitive bid. The largest $q_U$ in $A_0$ is zero. Comparing any agent on any chore she owns with such a member of $A_0$ gives $w_U\le(1+\Lambda^{-50})/(1-16\gamma)$, hence $q_U\ge-17$.

The cost table allows a tiny chore to cost a specialist as much as a large one. We first rule out any such assignment. We do so before using the first-order comparison of bids that the parameters $q_U$ suggest.

\begin{lemma}\label{lem:guards}
No guard receives a tiny chore. Every agent holds at most $3k$ large chores and has $s_U\le 30k$. No agent receives any chore at cost $L(64)$. Every member of $\mathcal S$ has $q_U\le25$, and $Y$ receives only chores of $R$.
\end{lemma}
\begin{proof}
At least $G_0-2kN_{\rm g}$ members of $A_0$ have no large chore, and one of these holds mass at most
\[
       \frac{(1+8\gamma)G_0+2dG}{G_0-2kN_{\rm g}}<1.1 .
\]
A guard comparing toward this agent can keep no large chore after $k$ deletions. Thus every guard has at most $k$ large chores.

\emph{No guard receives a reserve chore.} Some large chore $g$ belongs to a non-guard $V$, since there are more than $kN_{\rm g}$ large chores. If guard $P$ held $e\in R$, applying \Cref{eq:bid} twice would give
\[
   \frac{\mu(1+128\gamma)}{10}
     =\frac{c_P(e)}{c_P(g)}
     \le(1+\Lambda^{-50})^2\frac{c_V(e)}{c_V(g)}
     \le (1+\Lambda^{-50})^2\frac{\mu(1+8\gamma)}{10(1-8\gamma)} ,
\]
which is impossible.

\emph{A first bound on specialists.} Averaging over the guards, one has at most $k+2dG/(\mu N_{\rm g})\le \Lambda^{16}$ chores in total. Comparison toward that guard bounds each agent's total cost by $11(1+\delta)\Lambda^{16}+11k$. Consequently each has at most $D=\Lambda^{17}$ large chores and tiny mass at most $D$. Since $D|\mathcal S|<G_0$, some member of $A_0$ receives a reserve chore. Comparing that bid with any specialist's bid on the same chore yields
\[
            1-8\gamma\le(1+\Lambda^{-50})w_U(1+8\gamma).
\]
In particular $q_U\le 25$, and the sharper bound $q_Y\le\xi$ follows because $Y$ bids at the full discount. No specialist can win at cost $L(64)$ against the member of $A_0$ with weight one. Also $Y$ loses every tiny chore outside $R$ to that member.

\emph{The guards' weights.} If any guard had $q_U>\xi$, she would beat all of $A_0$ on all large chores by more than the tolerance in \Cref{eq:bid}. All $kN_{\rm g}$ large guard chores would then have to go to guards. This exhausts their capacity. The only remaining eligible agents for the $h_0$ chores of type $H_0$ are then the collectors in $C_0$. But $D|C_0|\le200d\Lambda^{27}<h_0$. Thus every guard has $q_U\le\xi$, and every tiny chore is cheaper in weighted terms at some member of $A_0$. Comparing toward a guard now bounds each agent's cost by $11(1+\delta)k+11k$. This proves the stated bounds.
\end{proof}

\paragraph{Scores.}
For agents evaluated at the same nominal size, \Cref{eq:bid} implies
\begin{equation}\label{eq:score}
             q_U-a_{Ug}\ge q_V-a_{Vg}-\xi\quad(g\in X_U).
\end{equation}
Indeed $w_U(1+\gamma a_{Ug})=1+\gamma(a_{Ug}-q_U)-\gamma^2q_Ua_{Ug}$, with $|q_U|\le25$ and $|a_{Ug}|\le128$. We use this inequality only when both bids use $T$ or both use $L$.

For each $i>0$, put $\widehat q_i=\max_{U\in A_i}q_U$, and let $x_i$ be $\widehat q_i$ clipped to $[0,8]$. Put $x_0=\widehat q_0=0$. For $i>0$, every $U\in A_i$ has $q_U\ge-\xi$ by comparing a chore she owns against a member of $A_0$ of weight one. Further, comparing a reserve chore held in $A_0$ against any $A_i$ gives $\widehat q_i\le8+\xi$. Thus
\begin{equation}\label{eq:clip}
                    |\widehat q_i-x_i|\le\xi\qquad\text{for all }i .
\end{equation}

\begin{lemma}\label{lem:sensors}
For every $j,r$ we have $\max_{U\in C_{jr}}q_U\le x_j+r+3\xi$. No collector with $r<0$ gets a reserve chore. Every comparison agent satisfies $q_{F_{ijt}}\le x_i+3\xi$.
\end{lemma}
\begin{proof}
At least one $H_j$ chore must go outside $C_j$ since $3k|C_j|<h_j$. Its owner is a guard, a member of $A_0$, or a member of $A_j$. Her score on that chore is at most $x_j+\xi$. The collector bound follows from \Cref{eq:score}. If $r<0$, then $r\le-\eta/2$. A member of $A_j$ attaining $\widehat q_j$ beats every such collector on every reserve chore.

On $B_i$ the only possible recipients are ordinary agents and comparison agents, by \Cref{lem:guards} and the table. Comparison agents together take mass at most $30k|\mathcal F|<\gamma G$. Thus some ordinary agent wins on $B_i$ and has score at most $x_i+\xi$. This gives the last claim.
\end{proof}
\subsection{Controlling the reserve}\label{sec:reserve}
Let $a_i$ be the average trimmed cost $c_U^{-k}(X_U)$ over $U\in A_i$. We first give a lower bound on $a_0$. The issue is that we do not yet know which agents of $A_0$ are competitive on their private reserves.

\begin{lemma}\label{lem:root}
We have $a_0\ge1+\gamma(f_0(x)-6\eta)$. Moreover,
\[
                    q_U\ge x_i-2\xi\qquad(U\in A_i).
\]
Each reserve chore that goes to $A_0$ goes to its own private owner.
\end{lemma}
\begin{proof}
\emph{A preliminary bound on $Y$.} If $q_U<-\xi$ for some $U\in A_0$, the member of $A_0$ with weight one beats her on every chore outside $R_U$. In this case $c_Y(X_U)\le(1-8\gamma)(1+8\gamma)\le1$. Otherwise no reserve chore goes to a different member of $A_0$, since its private owner enjoys a discount of $8\gamma$. Averaging over the at least $G_0-2kN_{\rm g}$ members without a large chore in this latter case gives a member $U$ with
\[
               c_Y(X_U)\le 1+(1+\gamma)\frac{2dG}{G_0-2kN_{\rm g}}.
\]
In either case $Y$ compares toward $U$ and loses at most $k\mu$ to deletions on her own reserve chores. Hence
\begin{equation}\label{eq:rough}
            c_Y(X_Y)\le 1+\Lambda^{-19},\qquad
            s_V\le 1+2\Lambda^{-19}\quad(V\in A_i,\ i>0).
\end{equation}
For the latter inequality, $V$ sees $Y$'s bundle at cost $c_Y(X_Y)/(1-8\gamma)$. Each tiny chore $V$ holds costs her $\mu$, and at most $k$ can be deleted.

\emph{Counting the reserve and private work together.} Take the union of $R$ and all nonreference private blocks. Its mass is $(1+8\gamma)G_0+(d-1)G$. Outside $A_0$, only nonreference ordinary agents, comparison agents, $Y$, and collectors with positive midpoint can receive this work. By \Cref{eq:counts}, \Cref{eq:rough}, and \Cref{lem:guards,lem:sensors}, its mass in $A_0$ is at least
\[
 (1+8\gamma)G_0
 -2\Lambda^{-19}(d-1)G-30k(1+40d\Lambda+200d^2\Lambda^{10})
 \ \ge\ (1+8\gamma-\delta/10)G_0 .
\]
This estimate allows transfers in both directions. The potential error is small because we multiplied the preliminary error for $Y$ by the size of the smaller groups.

\emph{The signal of the reference group.} If $r<-x_j-5\xi$, every collector in $C_{jr}$ loses $S_{0jr}$ to the best member of $A_0$, by \Cref{lem:sensors}. Only members of $A_0$ can then hold these chores. The total mass of these blocks and $B_0$ is at least $\gamma G_0(f_0(x)-3\eta)$. Indeed, replacing an endpoint by the last included interval loses length at most $\eta/2+5\xi<\eta$ per second index, and each slope is at most $3/d$. At most $30k|\mathcal F|$ of this mass goes to comparison agents. The rest costs its recipients its full mass. Including the preceding count at the worst discount and deleting at most $k$ tiny chores per agent gives
\[
 a_0\ge (1-8\gamma)(1+8\gamma-\delta/10)
       +\gamma(f_0(x)-3\eta)-30k|\mathcal F|/G_0-k\mu
       \ge 1+\gamma(f_0(x)-6\eta).
\]

\emph{Pinning every ordinary agent.} If $q_U<\widehat q_i-\xi$ for some $U\in A_i$, the best agent of her group beats her everywhere except her private block. Thus her bundle costs every member of $A_0$ at most $1+8\gamma$. But $f_0(x)\ge24$, so $a_0>(1+\delta)(1+8\gamma)$, a contradiction. This proves the score bound via \Cref{eq:clip}. It also ensures that reserve chores cannot move between members of $A_0$.
\end{proof}

The upper bound on a collector's score came from competition for large chores. For the reverse bound, a whole class of collectors with low scores would have to live on a small supply of signals.

\begin{lemma}\label{lem:collect}
For every $j,r$,
\[
    \max_{U\in C_{jr}}q_U\ge \min\{8,x_j+r\}-5\xi .
\]
\end{lemma}
\begin{proof}
Otherwise no such collector could win on $H_j$ against $A_j$ or on $R$ against its private owners. Every collector in this set would hold only the matching signal chores. Comparison from $A_0$, using \Cref{lem:root}, requires mass at least $1/2$ for each. But the available mass is at most $3\gamma\eta\sum_{i:\ S_{ijr}\ \mathrm{present}}G_i/d$, less than half the number of these collectors.
\end{proof}

\paragraph{Reading the signal.}
On a signal block $S_{ijr}$, a collector in $C_{jr}$ competes with row $i$ and the reference group. A comparison agent may also receive chores of row $i$ when $i>0$. Two consequences of \Cref{lem:sensors,lem:collect} will be useful.
\begin{itemize}
\item If $x_i\le15/2$ and $r>x_i-x_j+10\xi$, no member of $A_i$ can receive any of this block. Indeed, a collector scores above $x_i+4\xi$. Hence the common and signal mass of row $i$ held by $A_i$ is at most $\gamma G_i(f_i(x)+3\eta)$.
\item If $i>0$, $x_i>1/2$, and $r<x_i-x_j-10\xi$, no collector or member of $A_0$ can receive any of this block. All of it goes to $A_i$ or comparison agents. The common block and the signal blocks satisfying this strict inequality have mass at least $\gamma G_i(f_i(x)-3\eta)$.
\end{itemize}
Both estimates use the same endpoint calculation as in \Cref{lem:root}. The upper estimate remains valid for the truncated grid of row zero.

\subsection{Recovering the circuit solution}
The order of the two comparisons matters. We first exclude the lower end of the interval. This prevents the reference group from receiving any work of a different row. Only then do we need an accurate upper bound on $Y$'s cost.

\paragraph{Comparison toward group $i>0$.}
Suppose $x_i\le15/2$. No agent of $A_i$ can hold any reserve, since its private owner scores at least $8-2\xi$. Each member without large chores holds only row $i$ tiny chores and at most one unit of private work. There are at least $G-h_i$ such members. By the upper signal estimate, some such $V$ satisfies
\begin{equation}\label{eq:upper}
      s_V\le 1+\gamma\frac{G}{G-h_i}(f_i(x)+3\eta)
               \le1+\gamma(f_i(x)+4\eta).
\end{equation}
Choose the first grid point $t\ge-x_i+\eta$ and consider $F=F_{0it}$. Her score parameter is at most $3\xi$. She loses every row $i$ tiny chore to its private owner or another appropriate member of $A_i$, since $q_F-t\le x_i-\eta+3\xi$. She also loses every reserve chore. Thus she holds only $B_0$. Comparisons from $A_0$ toward $F$ and then from $F$ toward $V$ give
\[
       a_0\le (1+\delta)s_F,\qquad
       s_F\le (1+\delta)(1+\gamma t)s_V+k\mu .
\]
Using \Cref{lem:root}, \Cref{eq:upper}, and $t\le-x_i+2\eta$ yields
\begin{equation}\label{eq:low}
                    f_0(x)\le f_i(x)-x_i+20\eta .
\end{equation}
For clarity, in expanding the products, $|t|\le9$, $|f_i|\le45$, $k\mu\le\delta$, and $10000\gamma^2<\delta$. Hence every $i>0$ with $x_i\le15/2$ has $R_i(x)\ge-20d\eta$ by \Cref{eq:cancel}. Since $R_i(x)<-1$ whenever $x_i\le1/2$, every positive index satisfies $x_i>1/2$.

\paragraph{The reference cost after the first comparison.}
The reference group can no longer hold tiny chores from any other row, by \Cref{lem:root}. The members without large chores each hold at most their own reserve and a share of the common and signal chores of row zero. Applying the upper signal estimate to row zero and averaging, some such member $U$ has
\[
 c_Y(X_U)\le(1-8\gamma)(1+8\gamma)
     +(1+\gamma)\frac{\gamma G_0(f_0(x)+3\eta)}{G_0-2kN_{\rm g}}
     \le 1+\gamma(f_0(x)+4\eta).
\]
Consequently $c_Y(X_Y)\le1+\gamma(f_0(x)+7\eta)$.

\paragraph{Comparison from group $i>0$.}
Each row $i$ keeps its private work except for possible losses to comparison agents. Adding the lower signal estimate, counting any reserve receipts as additional work, and trimming gives
\[
 a_i\ge 1+\gamma(f_i(x)-3\eta)-30k|\mathcal F|/G-k\mu
       \ge1+\gamma(f_i(x)-5\eta).
\]
Choose the first grid point $t\ge x_i+\eta$ and put $F=F_{i0t}$. On every reserve chore her score is at most $x_i+3\xi-t+8$, too low to beat its private owner. She therefore holds only $B_i$. Every member of $A_i$ sees this block at cost $T(0)$ per chore. The comparisons from $A_i$ toward $F$ and then from $F$ toward $Y$ yield
\[
 a_i\le(1+\delta)s_F,\qquad
 s_F\le (1+\delta)\frac{1+\gamma(t-8)}{1-8\gamma}c_Y(X_Y)+k\mu .
\]
The fraction is $1+\gamma t/(1-8\gamma)$. Expanding as before and using $t\le x_i+2\eta$ gives
\[
               f_i(x)\le f_0(x)+x_i+25\eta .
\]
This implies $R_i(x)\le25d\eta$, excluding $x_i\ge15/2$. Hence \Cref{eq:low} also applies to every positive index. Together the inequalities give $|R_i(x)|\le25d\eta<\tau/16$. We decode by \Cref{lem:decode}.

\paragraph{Size and complexity.}
All counts are polynomial in $d$ and $k$. The common scaling gives positive integers bounded by $22\Lambda^{63}$, and $n\ge \Lambda^{60}$. For fixed $k$ the reduction and the extraction, including the linear program of \Cref{lem:support}, take polynomial time in the input circuit size. This proves \Cref{prop:robust}.

\subsection{Further hardness results}\label{sec:further}
Two variants of the reduction give further hardness results, which we prove in \Cref{sec:variants}. The first allows the number of deletions to grow with the input, and the second makes the costs of each chore nearly the same for all agents. The construction for the second variant is also used in \Cref{sec:copies}.

\begin{proposition}\label{prop:many}
Fix $C>0$ and $0<\varepsilon<1/3$. Let $k(n,m)$ be a polynomial-time computable positive integer satisfying
\[
                  k(n,m)\le C\max\{n^{1-\varepsilon},m^{1/3-\varepsilon}\}.
\]
Computing an EF$k(n,m)$ and fPO allocation of indivisible chores is \ppad-complete even if each agent has at most four distinct costs, all positive integers polynomially bounded in $n$. Hardness persists for $(1+1/n)$-EF$k(n,m)$ and $(1+n^{-4})$-fPO.
\end{proposition}

\begin{proposition}\label{prop:near}
For every fixed positive integer $c$, computing an EF1 and fPO allocation of indivisible chores is \ppad-complete even if the costs are positive, polynomially bounded integers and
\[
                  \max_i c_{ig}\le (1+n^{-c})\min_i c_{ig}
                  \qquad\text{for every chore }g.
\]
\end{proposition}

\section{Approximation Algorithms for Chores}\label{sec:trade}

We prove \Cref{thm:trade} in \Cref{sec:slots,sec:po-approx,sec:fpo-approx,sec:compression} and discuss \Cref{thm:alternative} in \Cref{sec:rounding}. Consider a chore that costs very little to a few agents and a great deal to everyone else. Fractional efficiency may require one of these few agents to take the chore. If many such chores have the same set of minimizers, rounding on the supported edges can leave an agent with two expensive chores even when some agents have very little work. We first balance the payments for the chores and then change the recipients of some expensive chores. The two rows of \Cref{thm:trade} differ in this last step.

\subsection{Earning-restricted equilibria and rounding}\label{sec:slots}

As in \Cref{sec:prelim}, we set aside the chores with zero cost to some agent and write $m$ for the number of remaining chores. The cases $n=1$ and $m=0$ are immediate. If $1\le m\le n$, assign the chores to distinct agents so as to minimize the product of their costs. Applying \Cref{lem:match} below with $p_g=\min_i c_{ig}$ gives fPO, and EF1 is immediate. Assume henceforth that $m>n$.

In an earning-restricted equilibrium with common earning limit $b$, each chore $g$ has a price $p_g>0$ and pays out $q_g=\min\{p_g,b\}$. For a bundle $S$, write $q(S)=\sum_{g\in S}q_g$, and define $q^{-k}(S)$ from $q$ as $p^{-k}(S)$ is defined from $p$. Write $B_{ig}\ge0$ for the payment to agent $i$ from chore $g$, so that $\sum_iB_{ig}=q_g$, and write $e_i=\sum_gB_{ig}$ for the total earning of agent $i$. Each agent has a target earning, which we allow to be met up to a small relative error. Whenever $B_{ig}>0$, however, we require $c_{ig}/p_g=\min_f c_{if}/p_f$ exactly. Dividing each row of costs by its minimum ratio, which preserves all the guarantees we consider, we may assume
\begin{equation}\label{eq:normal}
 c_{ig}\ge p_g\quad\text{for all }i,g,\qquad c_{ig}=p_g\quad\text{if }B_{ig}>0 .
\end{equation}
We compute such equilibria by the algorithm of \citet{Mur26} with unit target earnings and a common limit whose total over all chores is at least $n$. For relative error $\lambda$, its running time is polynomial in the input length and $1/\lambda$, and when the limits sum to exactly $n$ it returns an exact equilibrium.

Set $y_{ig}=B_{ig}/q_g$. Each chore has total fraction one. Following the sorted-slot rounding of \citet{ST93}, as adapted to chores by \citet{QFLLC26}, lay out agent $i$'s fractions in order of nonincreasing $p_g$. Partition the resulting interval into unit slots, completing the last slot with a dummy fraction of payout zero when necessary. The total padding is an integer, since the total original length is $m$. Split the padding into this many dummy chores of unit length. The lengths of intersections with slots give a doubly stochastic matrix between chores and slots. By the Birkhoff--von Neumann theorem, this matrix is a convex combination of perfect matchings on its positive entries. Such a decomposition can be computed in polynomial time by repeatedly finding a perfect matching in the support of the residual matrix and subtracting its minimum entry along the matching. Each step removes at least one positive entry, and the residual remains a multiple of a doubly stochastic matrix, so by Hall's theorem its support contains a perfect matching until the residual is zero.

We use the convex coefficients as probabilities in the analysis. Each matching gives an integral allocation by assigning the real chores to the owners of their slots. Write $Q_i=q(X_i)$. Let $L_i$ and $U_i$ be the sums over $i$'s slots of the minimum and maximum payouts among the chores of positive length in each slot, respectively. For every matching,
\begin{equation}\label{eq-finite-range}
   L_i\le Q_i\le U_i,\qquad U_i-L_i\le b,
   \qquad q^{-1}(X_i)\le L_i\le e_i=\mathbb E Q_i.
\end{equation}
Indeed, the maximum in each slot after the first is at most the minimum in the preceding slot. Summing gives both the bound on the width and the bound after deleting a largest payout. The expectation identity follows from the matching marginals.

For $0<a<1$ the width bound gives
\begin{equation}\label{eq-finite-tail}
      \Pr\big[Q_i<e_i-(1-a)b\big]<a .
\end{equation}
If this event has positive probability, then $U_i\le L_i+b<e_i+ab$. Writing $s$ for its probability, we obtain $e_i<s(e_i-(1-a)b)+(1-s)(e_i+ab)$ and hence $s<a$.

For \Cref{thm:trade} take $b=1$. To make room for the cost compression in \Cref{sec:compression}, set
\[
 h=\frac{\varepsilon}{100n^3},\qquad d=1+\varepsilon-h.
\]
We seek an outcome in which each agent receives a total payout of at least $\varepsilon$. If $m/n\ge d$, use unit target earnings, limit $1/(d-h/2)$ and relative error $h/(4d)$, then multiply prices and payments by $d-h/2$. This gives $d-h\le e_i\le d$. By \Cref{eq-finite-tail} with $a=2h$, the probability that $Q_i<\varepsilon$ is at most $2h$. If $m/n<d$, use unit target earnings and limit $n/m$, then scale by $m/n$. All payouts are one and each agent has at least one full slot. In either case, a matching is \emph{good} if every $Q_i\ge \varepsilon$, and
\begin{equation}\label{eq:good}
 \Pr[\text{good}]\ge 1-2nh,\qquad q^{-1}(X_i)\le d,\qquad Q_i\le d+1 .
\end{equation}
We will select a good matching from the computed list. All algorithms are deterministic.

Order the chores so that $p_1\ge\cdots\ge p_m$, breaking ties by index. If we set aside the first $r\le n$ chores, write $H_r=\{1,\ldots,r\}$ and $t_r=\max\{1,p_{r+1}\}$. For $g\notin H_r$ we have $p_g\le t_r q_g$. Thus each remaining bundle has price at most $(d+1)t_r$, and price at most $dt_r$ after one deletion.

\subsection{Approximate Pareto optimality}\label{sec:po-approx}

Take the first good matching in the computed list. Let $R_i(r)=p(X_i\setminus H_r)$ and let $R_{(j)}(r)$ denote the $j$th smallest of these $n$ numbers. Choose the largest $r\in[n]$ for which
\[
 p_r\ge\max\{1,R_{(r)}(r)\}.
\]
Use $r=0$ if no such index exists. Remove $H_r$ and choose the $r$ agents with smallest remaining prices, breaking ties by index. In increasing order of index, each chosen agent takes her least costly remaining chore in $H_r$. Call the resulting allocation $A$ and put $t=t_r$. A similar picking step appears in \citet{GM25}, and \citet{Mur26} uses a related threshold-based selection of expensive chores and their recipients.

A chosen agent can delete her new chore. The price she retains is at most $p_r$ and at most every unchosen agent's price. Every chosen agent receives a chore of price at least $p_r\ge t$ when $r>0$. Hence the chosen agents satisfy EF1 against everyone by \Cref{eq:normal}.

Every unchosen agent has price at least $\varepsilon t$. Indeed, when $t=1$, at most $r$ agents lost any chore, and all original bundles had price at least $\varepsilon$. When $t>1$ and $r<n$, maximality gives
\[
 R_{(r+1)}(r)\ge R_{(r+1)}(r+1)>p_{r+1}=t .
\]
The trimmed cost of an unchosen agent is at most $dt$. Thus $A$ is $(d/\varepsilon)$-EF1.

If $r=0$, the allocation is supported. Otherwise let $g$ be the last chore picked. Every chosen agent $i$ could have picked $g$ and retained a bundle costing at most $p_r\le c_{ig}$. Hence $c_i(A_i)\le2c_{ig}$. Every unchosen agent $i$ has $c_i(A_i)\le(d+1)t\le(d+1)c_{ig}$. In any integral reallocation someone takes $g$ whole. That agent cannot improve by a factor strictly greater than $d+1$. This proves $(d+1)$-PO.

\subsection{Approximate fractional Pareto optimality}\label{sec:fpo-approx}

A fractional alternative can divide the last chore. We instead choose a matching that supplies a lower bound on the weighted cost of every fractional allocation. The following inequality for the matching dual will pay for the rounding error.

\begin{lemma}\label{lem:match}
Let $H$ consist of $r$ chores, $1\le r\le n$, and suppose $0<p_g\le c_{ig}$ for all $g\in H$ and all $i$. There are weights $w_i\ge1$ and numbers $P_g=\min_i w_i c_{ig}$ such that every injection $a:H\to N$ minimizing $\prod_{g\in H}c_{a(g)g}$, which we call a \emph{minimum-product injection}, satisfies
\[
 P_g=w_{a(g)}c_{a(g)g},\qquad w_i=1\quad\text{if }i\notin a(H).
\]
Writing $v_i=w_i-1$, $\Delta_g=P_g/p_g-1$, $V=\sum_i v_i$ and $D=\sum_{g\in H}\Delta_g$, we can choose these weights in polynomial time so that
\begin{equation}\label{eq:dual-gain}
 D-V\ge\max_{g\in H}\Delta_g,\qquad V\le(1-1/r)D.
\end{equation}
\end{lemma}

\begin{proof}
Start with one minimum-product injection $a$. For each $g$ put an arc from $a(g)$ to every $j$ with gain $c_{a(g)g}/c_{jg}$. There is no cycle of product greater than one, since shifting the chores along the cycle would improve the matching. The same holds for paths ending at an unmatched agent. Take $w_j$ to be the largest product on a path ending at $j$, including the empty path of product one. Simple paths suffice, and $w_j\ge w_{a(g)}c_{a(g)g}/c_{jg}$. These weights have the claimed equalities for $a$. For any injection $a'$,
\[
 \prod_{g\in H} c_{a'(g)g}\ \ge\
 \frac{\prod_{g\in H}P_g}{\prod_{g\in H}w_{a'(g)}}
 \ \ge\ \frac{\prod_{g\in H}P_g}{\prod_i w_i}.
\]
Equality holds throughout for $a$, so it must hold for every optimum.

Now $D-V=\sum_g(\Delta_g-v_{a(g)})$ is a sum of nonnegative terms. Choose $g^*$ maximizing $\Delta_g$ and a simple maximum-product path ending at $a(g^*)$. It starts at weight one, and every arc is tight, since any improvement of a prefix would improve the whole walk. On a tight arc from $a(g)$ to $j$ we have $P_g=w_j c_{jg}\ge w_j p_g$. Thus the term for $g$ is at least $v_j-v_{a(g)}$. The terms along the path sum to at least $v_{a(g^*)}$. The path does not use $g^*$, whose term supplies the remaining $\Delta_{g^*}-v_{a(g^*)}$. This gives the first inequality in \Cref{eq:dual-gain}, and the second follows by averaging.

For computation, minimize the sum of the logarithms of the costs by successive shortest augmenting paths in the assignment network. A reverse arc negates the logarithm. The current minimum-cost flow has no negative residual cycle, so simple shortest paths suffice. Distances can be compared exactly as products and quotients of at most $O(n+m)$ rationals using Bellman--Ford. A secondary additive integer objective is handled by lexicographic comparison. The same path computation with products gives the weights. All intermediate numbers have polynomial bit length.
\end{proof}

Take $r=\min\{n,|\{g:p_g>1\}|\}$, $H=H_r$ and $t=t_r$. When $r=0$, any good outcome is fPO and $(d/\varepsilon)$-EF1. Otherwise fix the weights of \Cref{lem:match} before selecting a rounding outcome. For each good outcome $X$, remove $H$ and reassign it by a minimum-product injection, breaking ties to maximize the number of chores returned to their owners in $X$. Denote the result by $A$.

Every agent who loses a chore of $H$ receives one. Indeed, an unmatched former owner could take back one of her chores at cost $p_g$, weakly decreasing the product and strictly improving the tie break. Thus unmatched agents keep their entire original bundles. If $t>1$, everyone is matched. In all cases every bundle has price at least $\varepsilon t$. A matched agent can delete the new chore and retain cost at most $(d+1)t$. An unmatched agent has trimmed cost at most $dt$. By \Cref{eq:normal} this gives $((d+1)/\varepsilon)$-EF1.

Every fractional allocation has weighted cost at least
\[
 L=\sum_{g\notin H}p_g+\sum_{g\in H}P_g\ge tD.
\]
The reassigned chores attain their minima for the same weights regardless of the tie break. Consequently the excess weighted cost of $A$ over $L$ equals
\[
 Z(X)=\sum_i v_i p(X_i\setminus H).
\]
This nonnegative expression is defined on the entire list of matchings. Put $z_i=\sum_{g\in H} y_{ig}$. If $y_{ig}>0$ for $g\in H$, then $c_{ig}=p_g$ and $w_i p_g\ge P_g$. It follows that $\sum_i v_i z_i\ge D$. Using the matching marginals, $q_g=1$ on $H$, and \Cref{eq:dual-gain}, we get
\begin{align*}
 \mathbb E Z &\le t\sum_i v_i(e_i-z_i)
 \le t(dV-D)\\
 &\le t\bigl(d-1-d/n\bigr)D
 \le \max\{0,d-1-d/n\}L .
\end{align*}
Select a good matching minimizing $Z$. Its excess is at most the expectation divided by the probability of a good matching. In particular,
\begin{equation}\label{eq:condition}
 \frac{Z}{L}\le\frac{\max\{0,d-1-d/n\}}{1-2nh}
 \le (1-1/n)\varepsilon-h .
\end{equation}
For the last inequality, the right side is positive and, before dividing, the difference between $(1-1/n)\varepsilon-h$ and $d-1-d/n$ is $(1-h)/n$, larger than $2nh \varepsilon$. Any simultaneous fractional improvement by a factor strictly exceeding $1+Z/L$ would have weighted cost below $L$. Hence $A$ is $(1+(1-1/n)\varepsilon-h)$-fPO.

\subsection{A strongly polynomial implementation}\label{sec:compression}

So far the equilibrium computation depends on the bit length of the costs. To remove this dependence, we compress the costs while preserving the comparisons we need between an integral bundle and a possibly fractional bundle.

\begin{lemma}\label{lem:compress}
Fix a positive row of costs $c$ and $M>1$. Sort the row, set its smallest entry to one and replace each consecutive ratio $r$ by $\min\{r,M\}$. Denote the resulting row by $\widehat c$. For any nonempty integral bundle $A$ and any $x\in[0,1]^m$,
\[
 \frac{\widehat c(x)}{\widehat c(A)}
 \le \frac{c(x)}{c(A)}+\frac{m}{M}.
\]
\end{lemma}
\begin{proof}
For a most costly $g\in A$ let $s=c_g/\widehat c_g$. The ratios $c_f/\widehat c_f$ are nondecreasing in the sorted order, so $c(A)\le s\widehat c(A)$. Entries with ratio at least $s$ contribute at most $c(x)/s$ to $\widehat c(x)$. Every other entry lies below a gap that was compressed to $M$, so it costs at most $\widehat c_g/M\le\widehat c(A)/M$. Summing and dividing proves the claim.
\end{proof}

Take $G=3/\varepsilon$, $M=10mG^2/h$ and $\tau=h/(10G)$. Compress each positive row and round its entries down to powers of $1+\tau$, giving $\widetilde c$. For every target factor $\gamma$ in the two rows of \Cref{thm:trade}, including the stronger fractional factor $1+(1-1/n)\varepsilon$, the algorithms run on the rows $\widetilde c$ achieve at most $\gamma-h$ in the corresponding guarantee. Indeed $h/\varepsilon\ge h$ for the fairness factors, and the efficiency bounds follow from $d+1=2+\varepsilon-h$ and \Cref{eq:condition}. For $m\le n$ apply the injective assignment directly to the rounded data.

Rounding increases the left side of \Cref{lem:compress} by a factor of at most $1+\tau$. Put $\gamma'=\gamma-h/2$. Since $1<\gamma'<\gamma\le G$, we have
\[
 (1+\tau)\left(\frac{1}{\gamma'}+\frac{m}{M}\right)
 <\frac{1}{\gamma'}+\frac{h}{2(\gamma')^2}
 <\frac{1}{\gamma-h}.
\]
Indeed, $\tau/\gamma'\le h/(10(\gamma')^2)$ and $(1+\tau)m/M\le h/(5(\gamma')^2)$. If $\gamma'$-EF1 failed on the original costs, the trimmed own bundle $A$ would be nonempty and the compared bundle $x$ would satisfy $c(x)/c(A)<1/\gamma'$. The same largest item can be deleted after rounding, contradicting $(\gamma-h)$-EF1 for $\widetilde c$. A forbidden efficiency improvement gives the same contradiction in every row, with $A$ the full own bundle and $x$ the corresponding part of the challenger. Strict improvement requires every $A$ to have positive cost. Thus we retain a margin of $h/2$ on the original costs.

For fixed $\varepsilon$ only polynomially many powers are needed, since the compressed entries are at most $M^m$. Enumerating powers and comparing rational numbers uses polynomially many operations and polynomial intermediate bit lengths. The bit lengths passed to the polynomial-time algorithms are bounded by a polynomial in $n$ and $m$ for fixed $\varepsilon$, independently of the input costs. This proves \Cref{thm:trade}.

For the common factor in the introduction let $\varepsilon_*=(\sqrt5-1)/2$. By bisection on $x^2+x-1$, take a rational $\varepsilon\in(1/2,\varepsilon_*]$ within $1/(10^5n^3)$ of $\varepsilon_*$. The increase in $1+1/\varepsilon$ is at most $4/(10^5n^3)<h/2$, and $2+\varepsilon$ only decreases. The construction still uses strongly polynomially many operations since $\varepsilon$ has $O(\log n)$ bits and is bounded away from zero.

\subsection{Keeping exact fractional efficiency}\label{sec:rounding}

Reassigning expensive chores can destroy support, so \Cref{thm:alternative} rounds an equilibrium using only supported edges. If an agent receives at most one chore priced above the limit, a single deletion brings her remaining cost down to her remaining payout. If she receives several, each additional deletion saves a full payout. This gives a different guarantee for each agent in the same allocation. The proof in \Cref{app:alternative} chooses the limit so that an agent risks receiving a $(k+1)$st expensive chore only if her first $k$ slots are full of expensive chores. Such an agent is already protected against a low payout, so a single probability bound handles both risks.

The next result bounds what is possible for the implied $\alpha_{n,k}$-EF$k$ guarantee if the parameters are fixed before the costs are seen. Allow arbitrary positive earning requirements $u_i$ and limits $z_g$, with exact row sums $u_i$ and column sums $\min\{p_g,z_g\}$. The rounding may use every edge minimizing $c_{ig}/p_g$ for its agent, including edges receiving zero payment.

\Needspace{8\baselineskip}
\begin{proposition}\label{prop:caps}
Let $n\ge3$, $k\ge1$, and $m\ge 6(k(n-1)+1)$. Fix any positive rational requirements and limits with $\sum_g z_g\ge\sum_i u_i$. For every rational $\nu>0$ there are positive rational costs and an exact earning-restricted equilibrium such that every supported integral allocation requires an EF$k$ factor of at least
\[
 \frac{k(n-1)+1}{(k-1)(n-1)+2}\cdot \frac{1-2k/m}{1+\nu}.
\]
\end{proposition}

The constructed costs satisfy $\max_i c_{ig}\le(1+\nu)\min_i c_{ig}$ for every chore $g$. For fixed $n$ and $k$, the bound approaches $\alpha_{n,k}$ as $m$ grows and $\nu$ tends to zero. The proof in \Cref{sec:caps} constructs costs for the prescribed parameters; it leaves open what is possible by selecting an equilibrium for its rounding properties.

\section{Goods with Copies}\label{sec:copies}

Let $N$ be a set of $n$ agents and $M$ a set of $m$ types of goods. Each type $g$ has $k_g\in[n]$ copies. Agent $i$ has nonnegative rational values $v_{ig}$ and receives at most one copy of each type. Write $X_i$ for the set of types she receives and $v_i(X_i)=\sum_{g\in X_i}v_{ig}$. A complete allocation uses all copies. A fractional allocation satisfies $0\le x_{ig}\le1$ and $\sum_i x_{ig}=k_g$, with utilities $\sum_g v_{ig}x_{ig}$. We require fractional Pareto optimality within this polytope. Ordinary EF1 requires
\[
       v_i(X_i)\ge v_i(X_j)-\max_{g\in X_j}v_{ig}
               \qquad(i,j\in N),
\]
with the maximum over the empty set taken to be zero. The removed good may belong to both bundles. For $\alpha$-EF1, where $\alpha\ge1$, multiply the left side by $\alpha$. In this section $k$ denotes a uniform number of copies, independent of the deletion budgets in other sections.

We prove \Cref{thm:copies} in a stronger form. Membership holds for arbitrary multiplicities (\Cref{sec:copy-membership}). For any fixed positive integer $c$, hardness holds with positive, polynomially bounded integer values satisfying $\max_i v_{ig}\le (1+n^{-c})\min_i v_{ig}$ for every type $g$, and for inverse-polynomial errors in fairness with exact fPO. The theorem includes every fixed rational fraction of $n$ strictly between zero and one and every fixed positive rational power of $n$ below one, with rounding. We prove \Cref{thm:copies-positive} in \Cref{sec:ceiling,sec:geometric,app:discount}.

\subsection{Goods as complementary chores}

Suppose $k_g=n-1$ for all $g$. Assign a chore of cost $c_{ig}=v_{ig}$ to the unique agent missing $g$, and let $Y_i$ be the resulting bundle of chores. The complement map $y_{ig}=1-x_{ig}$ is also a bijection on fractional allocations, with $v_i(x_i)=v_i(M)-c_i(y_i)$, where $M$ is the set of types. Thus fPO is identical on the two sides.

As in the duality of \citet{GHLT23}, deleting only goods in $X_j\setminus X_i$ gives precisely chores EF1. Ordinary EF1 gives the weaker condition
\begin{equation}\label{copies:weak}
 c_U(Y_U)-c_U(Y_V)\le \max_{g\notin Y_V} c_{Ug}.
\end{equation}
Even with fPO the distinction matters, as examples of \citet{GHLT23} and \citet{CES25} show; the latter already admits no finite multiplicative EF1 guarantee for the corresponding chores. The following example has the same property with identical costs. With three agents and identical costs $1,1,2$, give the two unit chores to one agent, the cost-two chore to a second and nothing to the third. The first agent retains cost one after one deletion and values the third agent's bundle at zero. Thus no finite multiplicative EF1 guarantee holds for chores. Yet \Cref{copies:weak} holds for every pair, and identical costs imply fPO. In fact, $\alpha$-EF1 on the goods side allows the additional term $(\alpha-1)c_U(M\setminus Y_U)$ on the right of \Cref{copies:weak}.

More generally, with $n-q$ copies of every type, the same map assigns every chore to the $q$ agents missing its type, as in \Cref{sec:near}. The complement identity and the inequality in \Cref{copies:weak} still hold. The construction of \Cref{sec:near} decodes the circuit from fPO and the inequality in \Cref{copies:budget}, which follows from \Cref{copies:weak} because every cost in that construction is at most $1+16\gamma$ before scaling.

For nonnegative valuations, an fPO allocation assigns each type $g$ to agents making the $k_g$ highest bids $w_i v_{ig}$ at some positive weights, with arbitrary choices at ties. This follows from the separation argument in \Cref{sec:prelim}. Conversely any such allocation maximizes weighted welfare and is fPO. We can recover weights from an allocation by linear programming, requiring $w_i\ge1$ and comparing each winner with each nonwinner of every type.

\subsection{A reduction when few copies are missing}\label{copies:direct}
Let $q\ge1$ and $n\ge qP(d)$, with $P$ as in \Cref{sec:near}. Build the instance of \Cref{sec:near} with these $n$ and $q$, and give every type $n-q$ copies, with values $v_{ig}=c_{ig}$. By \Cref{copies:decode}, a solution to the circuit can be recovered in polynomial time from the complement of any complete EF1 and fPO allocation of goods. Choosing $\gamma\le n^{-c}/512$ gives the stated ratios of values, as in the proof of \Cref{prop:near}.

\subsection{Intermediate multiplicities}\label{copies:pad-section}
Write $q=n-k$. If $n/q\ge P(d)$, we are done. Here is a short proof for general nonnegative valuations in the remaining regime. Whenever $k+1\ge P(d)$, build the one-missing-copy instance on $k+1$ agents and add $n-k-1$ agents who value everything at zero. No added agent can get a copy in an fPO allocation, as an original agent missing that type would strictly gain from taking it. Thus restriction preserves EF1 and fPO.

To obtain strictly positive, nearly identical values, we now give a reduction that preserves the ratio bound stated at the beginning of this section. All agents will have nearly the same value for every large good. We use extra goods to place the added agents halfway between the two integer bundle sizes allowed for the original agents.

\begin{lemma}\label{copies:pad}
If $a=\min\{k,q-1\}\ge P(d)$, the circuit reduces to the problem with $n$ agents and $k$ copies per type, with positive, polynomially bounded integer values.
\end{lemma}

\paragraph{The intended winners.}
Take $a$ agents $A$ and the construction of \Cref{copies:direct} with one missing copy on $A$. Write $M_0$ for its number of large goods. Thus
\begin{equation}\label{copies:count}
       aK<M_0<a(K+1),\qquad
       M_0-K-1 < (a-1)M_0/a < M_0-K .
\end{equation}
We call these goods and the small goods the original goods. We choose $\gamma$ below. There are $b=n-a\ge k+1$ added agents $B$. Choose $p=k-a+1$ of them to form a set $D$. Each original good should go to $D$ and any $a-1$ members of $A$.

We also use two kinds of auxiliary goods. A common good has nominal value one and is intended for all of $A$ and a specified set of $k-a$ members of $B$. An additional good intended only for $B$ has $k$ specified recipients there and nominal value in $[0.9,1]$. We call the sum of nominal values in a bundle its \emph{load}, counting original large goods at one each and ignoring small goods. If there are $F$ common goods, put $H=F+M_0-K$. We arrange that
\begin{equation}\label{copies:half}
             \text{every agent of $B$ has intended load } H-1/2.
\end{equation}
By \Cref{copies:count}, the average intended load in $A$ lies strictly between $H-1$ and $H$. We give the elementary construction for \Cref{copies:half} below.

\paragraph{Values.}
Let $W$ count the types that contribute to load. Set $\delta=\min\{1/(10^4W),1/(10n^c)\}$, and choose $\gamma$ in the original construction to satisfy both its earlier bound and $16\gamma\le\delta/100$, taking the smaller upper bound. On each good counted in the load, multiply its nominal value by the following factors.
\begin{itemize}
\item On original large goods, $A$ keeps the original values, within $1\pm\delta/100$. The factors are $1+\delta$ for $D$ and $1-\delta$ for $B\setminus D$.
\item On auxiliary goods the factor is $1+\delta$ for intended winners and $1-\delta$ for everyone else, except that agents of $A$ value every common good at exactly one.
\end{itemize}
On each small good retain the original values in $A$. Use factors $1+4\delta$ on $D$ and $1-4\delta$ on $B\setminus D$ relative to its nominal value. Thus on every good the ratio of maximum to minimum value is at most $(1+4\delta)/(1-4\delta)<1+n^{-c}$.

\paragraph{Why the winners are forced.}
In any EF1 and fPO solution, let $\ell_i$ be the load of agent $i$. The total value of all small goods to any agent is below $1/100$, and the deviation from nominal values on all other goods is at most $W\delta$. A single deletion is worth at most $1+\delta$. Hence
\begin{equation}\label{copies:spread}
               \max_i\ell_i-\min_i\ell_i<1.1 .
\end{equation}
Fix strictly positive supporting weights $w$. Every winner of a good bids at least as much as every nonwinner, where the bid is weight times value.

For each good counted in the load, draw arcs from omitted intended winners to unintended winners, matching them bijectively. On an original large good, choose the $a-1$ intended members of $A$ to include as many actual winners as possible. There are no arcs within $A$. For every arc $i\to j$ we have
\begin{equation}\label{copies:jump}
               w_j\ge (1+\delta/2) w_i ,
\end{equation}
by the value gap. Thus the graph is acyclic. Call a vertex with outgoing but no incoming arcs a source, and one with incoming but no outgoing arcs a sink. A source in $B$ has load at most $H-1.4$, and a sink in $B$ has load at least $H+0.4$.

\begin{lemma}\label{copies:bracket}
There are agents of load at most $H-1$ and at least $H$.
\end{lemma}
\begin{proof}
For the lower extreme assume there is no source in $B$, since otherwise we are done. Every member of $B$ who loses an intended good is reachable from $A$, so has weight at least $(1+\delta/2)w_-$, where $w_-=\min_{i\in A}w_i$. Let $A_-$ consist of the agents of $A$ with weights at most $(1+\delta/4)w_-$. They cannot gain any unintended auxiliary good.

At least one member of $A_-$ misses each original large good. Indeed, if all of $A_-$ win, so must the rest of $A$, since each of them strictly outbids a minimum-weight member. If all of $A$ win, an omitted member of $D$ would strictly outbid the minimum-weight agent of $A$, a contradiction. Since $M_0>aK$, some member of $A_-$ misses at least $K+1$ such goods. She has load at most $H-1$.

For the upper extreme assume there is no sink in $B$. Every member of $B$ getting an unintended good has weight at most $w_+/(1+\delta/2)$, where $w_+=\max_{i\in A}w_i$, by following arcs forward. A maximum-weight member of $A$ therefore receives every common good. She also receives every original large good if $w_+>(1+\delta/4)w_-$. Indeed, no member of $B\setminus D$ winning that good can outbid her, and without such a winner at least $a-1$ agents of $A$ win, while she strictly outbids a minimum-weight member.

Otherwise all members of $A$ strictly outbid any unintended winner in $B$ on common and original large goods. They all receive the common goods and jointly get at least $(a-1)M_0$ original large goods. By \Cref{copies:count} some member has load at least $H$.
\end{proof}

By \Cref{copies:spread,copies:bracket} there is neither a source nor a sink in $B$. If any arc exists, some path thus goes from $A$ back to $A$. By \Cref{copies:jump}, $w_+>(1+\delta/4)w_-$. As proved above, a maximum-weight agent of $A$ then has load at least $F+M_0=H+K$, contradicting \Cref{copies:spread,copies:bracket}. Hence all intended assignments hold on goods counted in the load.

\paragraph{Small goods and decoding.}
The same maximum-load contradiction rules out a large weight gap even in the absence of arcs, so $w_+\le(1+\delta/4)w_-$. Comparing any member of $D$ with the omitted agent of $A$ on an original large good gives weight at least $(1-\delta/100)w_-/(1+\delta)$. Similarly every member of $B\setminus D$ has weight at most $(1+\delta/100)w_+/(1-\delta)$. On every small good the bids divided by its nominal value and by $w_-$ are therefore above $1+2\delta$ on $D$, between $1-\delta$ and $1+\delta$ on $A$, and below $1-2\delta$ on $B\setminus D$. This proves the intended counts on every good.

Restricting to $A$ and original goods gives an fPO allocation with $a-1$ copies, since any fractional improvement could be extended to the full instance. The common goods cancel in comparisons within $A$, and their value is one. Since any deletion in these comparisons is worth at most $1+16\gamma$, we obtain exactly the bound in \Cref{copies:budget} needed for decoding.

\paragraph{Constructing the auxiliary goods.}
Here are details ensuring \Cref{copies:half} without divisibility assumptions. Put $m_i=M_0$ on $D$ and $m_i=0$ on $B\setminus D$, and let $\bar m$ be their mean in $B$. Use $F=bL$ common goods, cycling the $k-a$ positions among $B$ so each member receives $(k-a)L$. The required additional load of $i\in B$ is
\[
              qL+M_0-K-1/2-m_i .
\]
For every ordered pair $i,j$ of distinct agents in $B$, choose a set $S_{ij}$ of $k-1$ others, invariant under simultaneous cyclic shifts of the indices in the sense that $S_{i+1,j+1}=S_{ij}+1$ modulo $b$. This is possible since $b\ge k+1$. Create $R=100(M_0+n)$ pairs of goods for this ordered pair, with designated sets $S_{ij}\cup\{i\}$ and $S_{ij}\cup\{j\}$. Every member of $B$ is designated on $J=2k(b-1)R$ such goods. Give the two goods respective nominal values
\[
             \lambda+\frac{m_j-m_i}{2bR},
       \qquad \lambda-\frac{m_j-m_i}{2bR}.
\]
The adjustments cancel for common recipients and sum to $\bar m-m_i$ for agent $i$. Choose the positive integer $L$ nearest to $(0.95J-M_0+K+1/2+\bar m)/q$ and set $\lambda=(qL+M_0-K-1/2-\bar m)/J$. Then $|\lambda-0.95|\le q/(2J)$, so all values lie in $[0.9,1]$. The resulting load is as required. The number of goods and a common denominator are polynomially bounded, proving \Cref{copies:pad}.

\paragraph{Completing the reduction.}
For the hardness part of \Cref{thm:copies}, choose $n$ large enough that $\sqrt n\ge P(d)+1$ and $k(n)\ge P(d)$, with $k(n)<n$. The hypotheses guarantee such an $n$ of polynomial size, which can be found by testing successive integers. If $q=n-k(n)\le\sqrt n$, use the construction of \Cref{copies:direct}. Otherwise apply \Cref{copies:pad}. These reductions all use positive values.

\paragraph{Approximate EF1.}
The values on the hard family are polynomially bounded integers after scaling. Let $V$ be the largest value any agent assigns to the set of all types. If
\[
       (1+\varepsilon)v_i(X_i)\ge v_i(X_j)-\max_{g\in X_j}v_{ig}
\]
holds for all $i,j$ with $\varepsilon<1/V$, integrality gives exact EF1. Thus both hardness results apply to inverse-polynomial error in fairness with exact fPO. An FPTAS for this objective would put every problem in \ppad{} in polynomial time.

\subsection{Ceiling weights for goods with copies}\label{sec:ceiling}

We turn to \Cref{thm:copies-positive}. The difficulty is that a good of a given type may be worth much more to one winner than to another, even after weighting. We first show how to balance the winners' own bids. We then choose the bids so that this balance implies the desired bound on envy.

Set aside each type $g$ with at most $k_g$ positive bidders. At the end give it to every positive bidder and fill any remaining positions with zero bidders of smallest index. This maximizes its contribution to weighted welfare for all positive weights. Moreover, every observer values her own additional items at least as much as any other agent's additional items. Thus all EF inequalities persist with the original deletions. If all types have been set aside, we are done.

We call the remaining types \emph{real}. Let $a_{ig}$ be nonnegative rational entries on the real types, positive precisely where $v_{ig}>0$. In this subsection we also give every agent a \emph{private good}, with one copy, value $D>0$ to her and value zero to all other agents. For positive weights $w$, agent $i$ bids $w_i a_{ig}$. A type is \emph{compulsory} for $i$ if fewer than $k_g$ other agents bid at least as much as she does. Equivalently, she must win a copy under every way of breaking ties. Let $U_i(w)$ be her compulsory types, including her private good. We seek the greatest positive vector satisfying
\begin{equation}\label{eq:ceiling}
 w_i\sum_{g\in U_i(w)} a_{ig}\le1\qquad(i\in N).
\end{equation}
The feasible vectors are closed under coordinatewise maxima. Indeed, relative to the vector supplying a coordinate, the other bids can only rise. Compulsory wins persist under sufficiently small changes, so the feasible set is closed within the positive orthant. Small uniform weights are feasible and private goods bound all weights by $1/D$. Taking the maximum with a small feasible vector lets us restrict to a compact box. Thus a greatest vector exists. As in the single-copy setting \citep{Goods26}, we call its coordinates the \emph{ceiling weights}.

\begin{lemma}\label{lem:quota-ceiling}
The ceiling weights in \Cref{eq:ceiling} can be computed in strongly polynomial time.
\end{lemma}
\begin{proof}
We reduce the calculation to the ceiling algorithm for a single copy, Algorithm~2 of \citet{Goods26}. The main point is to let one agent's bid enter another agent's test without charging the former for a new win. All goods in the auxiliary instance have one copy.

Represent each real weight and each intermediate number in a calculation by an agent's weight $x$. Give this agent a separate witness with a weight constrained to equal $x$. To enforce equality, add a good worth $H$ to just these two agents. At weights above $1/H$, unequal weights would give one of them a compulsory bid exceeding one. Whenever we use $x$ as an input, give both agents the same bid. They cannot win the input comparison uniquely.

We can now impose $z\le\max\{Ax,By\}$ for positive rational $A,B$. Give a new good value $H$ to the agent representing $z$ and values $HA,HB$ to the two pairs representing $x,y$, respectively. All unspecified entries are zero. At equality the agent for $z$ has no compulsory charge. To impose $z\le\min\{Ax,By\}$, use two goods, one for each upper bound. A single input also implements scaling. For each $i,g$ with $a_{ig}>0$, sort the positive rival bids by a sequence of pairwise minimum and maximum operations, starting with the scaled inputs $w_j a_{jg}$. Use the output for the $k_g$th largest rival bid when it exists. The number of operations is polynomial, for instance by insertion sort.

Finally make one spending good for each such $i,g$. Give it value $a_{ig}$ to $i$ alone on her side of the comparison and value one to the output agent and its witness on the other side. If there are too few rivals, omit that side. With exact outputs this good charges $i$ precisely for a compulsory win. Keep the private goods of the real agents.

To specify the bounds, take $A_0\ge\max\{1,D,\max_{i,g}a_{ig}\}$ and let $\lambda$ be the minimum of one, $D$ and the positive real entries. Put $t=1/((m+2)A_0)$ and $H=2/(t\lambda)$. Give every witness and every intermediate agent a private good imposing the upper bound $2A_0/D$. At the uniform real weights $t$ the exact intermediate values are between $t\lambda$ and $A_0/D$. With equal witnesses this vector is feasible, so all the comparisons above work at the greatest vector. There, every output is at most its exact value by induction through the calculation. This can only enlarge the set of spending goods charged to a real agent. The projection is therefore feasible for \Cref{eq:ceiling}. Conversely, the greatest real vector dominates the uniform vector, and extends to a feasible vector with exact outputs and equal witnesses. This proves equality of the projections.

It remains to justify applying the cited algorithm to an instance with intentional ties. We use only its weight computation and leave the ties intact. In Section~5 of \citet{Goods26}, the hypothesis that no cycle has equal alternating products makes the final support a forest. For computing weights this hypothesis can be dropped. The peeling in Lemma~4 there uses only maximality, and the deletion argument in Lemma~14 uses that order. When the largest fundamental-cycle imbalance $\Phi$ exceeds one, Lemma~15 uses only a cycle achieving $\Phi$. Lemmas~16--18 bound path products by powers of $\Phi$ and locate the coordinates using finite spending tests. The proof of the finite-test subroutine in Section~5.7 retains zero signs as well as strict signs in comparisons and does not require a forest. At $\Phi=1$, both bounds of Lemma~16 coincide even if there are balanced cycles. Thus Algorithm~2 terminates with the exact weights, with the same operation and bit bounds. We perform no allocation in the auxiliary instance.
\end{proof}

For a real type $g$, write $p_g$ for the $k_g$th largest bid. Award a copy to every bid strictly above $p_g$, and let $h_g$ be the number of remaining copies, which go to bidders tied at $p_g$. If there are exactly $h_g$ tied bidders, all of them are compulsory. Otherwise we call the type \emph{contested}. The \emph{contested graph} is the bipartite graph on the agents and the contested types in which each contested type is adjacent to its tied bidders. We will arrange that this graph is a forest by breaking equalities between alternating products on simple cycles.

\begin{lemma}\label{lem:quota-round}
At the ceiling weights, if the contested graph is a forest, we can allocate the goods to highest bidders so that each agent's bundle has total own bid at least one and total own bid at most one after deleting at most one good. The allocation takes strongly polynomial time given the weights.
\end{lemma}
\begin{proof}
The argument extends the peeling and redistribution for one copy \citep{Goods26}. For a nonempty set of agents $S$, increase their weights by the same sufficiently small factor above one. At a contested type, a tied bidder in $S$ now wins compulsorily if at most $h_g$ tied bidders belong to $S$. Prior compulsory wins of these agents persist. Some agent in $S$ has total bid at least one at the old weights on the types now compulsory for her. Otherwise the increase could be chosen small enough to preserve feasibility, since agents outside $S$ can only lose compulsory wins. This contradicts greatestness.

Start with $S=N$, repeatedly remove such an agent, and award each contested type to its last $h_g$ tied bidders in the order of removal. This gives each agent the bids just used to certify her removal. Thus everyone reaches one. The order can be found by testing the stated counts, without numerical perturbations.

Root each contested tree at an agent and process agents from the root down. Each keeps all compulsory goods and her parent type if she holds it. She then keeps just enough of her held child types, in any order, to reach one. Pass each surplus copy to a child bidder who lacks it. Such a bidder exists because the number of tied positions is strictly smaller than the tied degree and the parent currently holds a tied position. Each agent still has all her initial goods at her turn and may have gained her parent type. The compulsory sum is at most one. Deleting the last necessary child type, or the parent type if no child was necessary, brings the total down to at most one.
\end{proof}

\subsection{A \texorpdfstring{$5/4$}{5/4}-approximation with exact fPO}\label{sec:geometric}

Suppose an agent's weighted value for a type is $b^2$ and the lowest winning weighted value is $p^2$. We would like to charge this agent $bp$. For a type the observer lacks, the winner's charge covers the observer's weighted value. For a shared type the difference between the observer's charge and the smallest possible winning charge satisfies
\begin{equation}\label{eq:quarter}
 bp-p^2\le b^2/4.
\end{equation}
The challenge is that the cutoff $p$ depends on the very weights that balance the charges. We find the cutoffs by a second fixed-point computation.

\paragraph{Preparation.}
Scale all values to nonnegative integers and let $C\ge1$ bound them. Set
\[
 B=100(n+m+1)(C+1),\qquad D=B^{-3},\qquad \eta=B^{-5}.
\]
We use positive rational approximations $a_{ig}$ to $\sqrt{v_{ig}}$ on positive entries and zeros elsewhere, with $1\le a_{ig}\le A=C+1$ on positive entries and $|a_{ig}^2-v_{ig}|\le B^{-5}$. We need two further properties. No simple cycle of positive entries in $a$ has equal alternating products. Also, every strict comparison of two products of at most $n$ entries on each side in $v$ persists in the matrix $a^2$ of entrywise squares.

For completeness, give the positive entries distinct exponents $j(i,g)$ from $1$ through $nm$. First replace $v_{ig}$ by $v_{ig}(1+\xi^{j(i,g)})$ with $\xi=B^{-4n-10}$. Strict comparisons persist by the integer gap, since a product changes by at most $C^n((1+\xi)^n-1)<1/4$. For an equality on a simple cycle, cancel the equal original products. The least positive exponent in the difference has coefficient $\pm1$, and all coefficients have magnitude at most $2^{n+1}$. Thus the perturbed products differ by at least $\xi^{nm}/2$. Approximate the new square roots from above by dyadics with squared values within $\xi^{nm}/B^{4n+10}$ of the perturbed entries. Telescoping the products bounds the additional error on either side by $n(C+1)^{2n}\xi^{nm}/B^{4n+10}$. This proves both properties with polynomial bit lengths.

\paragraph{Finding the cutoffs.}
For a positive vector $y$ on real types, let $z(y)$ be the ceiling weights of \Cref{lem:quota-ceiling} for entries $a_{ig}y_g$ and a private good of value $D$ for each agent. Define
\[
 F_g(y)=\text{the $k_g$th largest of the numbers }z_i(y)a_{ig}.
\]
If $y/r\le y'\le r y$ for $r\ge1$, the weights $z(y)/r$ are feasible for $y'$. Indeed the column factors do not affect rankings, and each compulsory bid can only fall under this change. Interchanging $y$ and $y'$ shows that the map $x\mapsto\log F(\exp x)$ is nonexpansive in the maximum norm. For $H=A/D$ and $L=1/(D+mAH)$, the map $F$ takes $[L,H]^m$ into itself. The private goods imply $z_i\le 1/D$, and the uniform weights $L$ are feasible whenever $y_g\le H$.

We compute a rational point satisfying
\begin{equation}\label{eq:cutoff}
 e^{-\eta}F_g(y)\le y_g\le e^\eta F_g(y)\quad\text{for all }g.
\end{equation}
We now specify the precision. Clip inputs to the logarithm of the box and call the resulting log map $f$. Choose an integer radius $R\ge1$ of polynomial magnitude whose symmetric cube contains the log box. Use the contraction $(1-\theta)f$ with dyadic $\theta$ a power of two in $[\eta/(16R),\eta/(8R)]$. After rescaling the cube, the maximum-norm contraction algorithm of \citet{Ope26}, in the form stated by \citet{Goods26}, gives a point within $\eta/16$ of its fixed point in the original coordinates. Its residual for $f$ is at most $2\eta/16+\theta R$. Clipping to the log box cannot increase this residual. Exponentiate to rational coordinates within $\eta/16$ in log distance and clip to the rational box. By nonexpansiveness the log residual increases by at most $2\eta/16$, proving \Cref{eq:cutoff}.

The contraction algorithm takes time polynomial in the dimension, the logarithm of the inverse contraction gap, the number of precision bits and the cost of its evaluation queries. For each query, approximate the clipped exponential inputs to the required relative accuracy and use \Cref{lem:quota-ceiling} on rational data. Nonexpansiveness bounds the error in the logarithms of the outputs by the error in the logarithms of the inputs. Exponentials on the bounded log box and logarithms of positive rationals admit dyadic approximations in polynomial time, for example by range reduction and Taylor expansion. Using extra precision for the rescaling by $R$ thus implements each query in polynomial time.

\paragraph{Bounding envy.}
Fix $z=z(y)$ and write $b_{ig}=z_i a_{ig}$, $p_g=F_g(y)$. The actual bids in the ceiling calculation are $b_{ig}y_g$. A cycle of ties would give equal alternating products in $a$, since the row and column factors cancel. Hence \Cref{lem:quota-round} applies. Discard the private goods and call the resulting allocation $X$. For $i\ne j$, let $S$ be $j$'s real bundle after the deletion in that lemma, allowing no real deletion if the deleted good was private. We have
\[
 \sum_{g\in S} b_{jg}y_g\le1,\qquad
 \sum_{g\in X_i} b_{ig}y_g\ge1-Dz_i .
\]
For $g\in S\setminus X_i$, $b_{ig}\le p_g\le b_{jg}$, so $b_{ig}^2\le e^\eta b_{jg}y_g$. For $g\in X_i\setminus S$, $b_{ig}\ge p_g$ gives $b_{ig}^2\ge e^{-\eta}b_{ig}y_g$. Subtracting the two sums over exclusive types yields
\begin{align*}
 \sum_{g\in S}b_{ig}^2-\sum_{g\in X_i}b_{ig}^2
 &\le e^\eta-e^{-\eta}(1-Dz_i)
       +\sum_{g\in S\cap X_i}(e^{-\eta}b_{ig}-e^\eta b_{jg})y_g\\
 &\le e^\eta-e^{-\eta}+Dz_i+\tfrac14\sum_{g\in S\cap X_i}b_{ig}^2 .
\end{align*}
Indeed, each common term is at most $(b_{ig}-p_g)p_g$ by \Cref{eq:cutoff}, and \Cref{eq:quarter} applies.

If $z_i<1$, the own-bundle bound implies $mA^2z_i^2\ge e^{-\eta}(1-Dz_i)>1/2$, so $1/z_i\le B$ in all cases. Divide by $z_i^2$ and return to the integer data. We obtain
\[
 v_i(S)-\tfrac54v_i(X_i)\le3\eta B^2+DB+3m B^{-5}<\tfrac14.
\]
A positive left side would be at least $1/4$. This proves $5/4$-EF1.

\paragraph{Returning to the original values.}
The winners maximize weighted welfare for $a^2$ with weights $z_i^2$. To support the same allocation for $v$, impose $w_j\ge w_i v_{ig}/v_{jg}$ for each winner $j$ and positive losing bidder $i$ of a type $g$. A simple directed cycle of product greater than one would persist for $a^2$, contradicting support there. As in \Cref{lem:match}, the largest path products from initial weights one give a positive solution. Hence the allocation is fPO for the original instance. All steps take polynomial time, which proves the first part of \Cref{thm:copies-positive}.

With one copy there are no common terms and the argument gives EF1. More directly, apply \Cref{lem:quota-round} to the original valuations after the usual private goods and perturbation \citep{Goods26}. Each observer's bid on a good is bounded by the owner's bid, so the two bounds of the lemma imply EF1. The resulting algorithm is strongly polynomial. For general multiplicities \Cref{app:discount} proves the strongly polynomial part of \Cref{thm:copies-positive} by replacing the fixed-point computation of the cutoffs with a sequence of discounts.

\section{Open Questions}\label{sec:open}

The first question asks how much of the fairness guarantee in \Cref{thm:trade} survives if we insist on exact fractional efficiency.

\begin{openquestion}[label={oq:constant}]
Can an fPO allocation of chores that is $c$-EF1, for an absolute constant $c$, be computed in polynomial time?
\end{openquestion}

By \Cref{prop:caps}, a positive answer requires going beyond supported rounding of an arbitrary equilibrium with predetermined parameters. For two deletions, the analogous question is whether an fPO allocation that is $c$-EF2 for an absolute constant $c<2$ can be computed in polynomial time.

\begin{openquestion}[label={oq:po}]
What is the complexity of computing an EF1 and Pareto optimal allocation of chores?
\end{openquestion}

Our hardness proofs separate the convex set of fractional cost vectors from a region of simultaneous improvements, which yields weights constraining the recipient of every chore. A PO allocation may still admit a fractional improvement, for instance one that exchanges a small fraction of an expensive chore for many cheap ones, so this separation is unavailable for PO.

\begin{openquestion}[label={oq:common}]
Can an EF1 and fPO allocation of chores be computed in polynomial time when the costs of all agents lie in a common set of three values?
\end{openquestion}

For a common set of two values, such an allocation can be computed in strongly polynomial time \citep{GMQ22}. The same question for every fixed number of common values is asked by \citet{Frontier26}. In \Cref{prop:robust} the sets of three costs may differ across agents.

\begin{openquestion}[label={oq:constant-hard}]
Does \ppad-hardness for chores persist if we allow a fixed positive relative error in fairness, in fractional efficiency, or in both?
\end{openquestion}

The errors in \Cref{prop:robust,prop:many} vanish with $n$. In particular, they do not rule out a polynomial-time approximation scheme that approximates fairness and fractional efficiency simultaneously.

\begin{openquestion}[label={oq:trade}]
For every fixed $0<\varepsilon\le1$, can one compute a $(1+1/\varepsilon)$-EF1 and $(1+\varepsilon)$-fPO allocation of chores in polynomial time?
\end{openquestion}

The matching that controls fractional efficiency may send an expensive chore to an agent with substantial work left in her bundle. Restricting the recipients to agents with little work gives a better envy guarantee, but then the matching dual need not control fractional alternatives that use the other agents.

\begin{openquestion}[label={oq:copies}]
What is the complexity of computing EF1 and fPO with two copies of each good? For arbitrary multiplicities, is there a polynomial-time approximation scheme for EF1 with exact fPO?
\end{openquestion}

The first question lies between the single-copy algorithm and \Cref{thm:copies}. For the second, \Cref{thm:copies-positive} gives a constant approximation and the integer gap in \Cref{sec:copies} rules out an FPTAS unless every problem in \ppad{} can be solved in polynomial time.

\clearpage
\begingroup
\small
\setlength{\bibsep}{3pt plus 1pt}
\bibliography{chores-hard}

@preamble{"\providecommand{\noopsort}[1]{}"}

@article{ACIW22,
  author = {Aziz, Haris and Caragiannis, Ioannis and Igarashi, Ayumi and Walsh, Toby},
  title = {Fair Allocation of Indivisible Goods and Chores},
  journal = {Autonomous Agents and Multi-Agent Systems},
  volume = {36},
  number = {1},
  pages = {3},
  year = {2022},
  doi = {10.1007/s10458-021-09532-8}
}

@inproceedings{ALRS23,
  author = {Aziz, Haris and Lindsay, Jeremy and Ritossa, Angus and Suzuki, Mashbat},
  title = {Fair Allocation of Two Types of Chores},
  booktitle = {Proceedings of the 22nd International Conference on Autonomous Agents and Multiagent Systems (AAMAS)},
  pages = {143--151},
  year = {2023},
  url = {https://arxiv.org/abs/2211.00879}
}

@misc{BalancedAddendum,
  author = {Cookson, Benjamin and Shah, Nisarg and Verma, Paritosh},
  howpublished = {Manuscript},
  title = {Addendum to {F}air and Efficient Balanced Allocations for Additive Valuations},
  year = {{\noopsort{2026b}}2026},
  url = {https://www.cs.toronto.edu/~nisarg/papers/balanced-ef1-fpo-addendum.pdf}
}

@inproceedings{BKV18,
  author = {Barman, Siddharth and Krishnamurthy, Sanath Kumar and Vaish, Rohit},
  title = {Finding Fair and Efficient Allocations},
  booktitle = {Proceedings of the 19th ACM Conference on Economics and Computation (EC)},
  pages = {557--574},
  year = {2018},
  doi = {10.1145/3219166.3219176},
  url = {https://arxiv.org/abs/1707.04731}
}

@article{CKMPSW19,
  author = {Caragiannis, Ioannis and Kurokawa, David and Moulin, Herv{\'e} and Procaccia, Ariel D. and Shah, Nisarg and Wang, Junxing},
  title = {The Unreasonable Fairness of Maximum {N}ash Welfare},
  journal = {ACM Transactions on Economics and Computation},
  volume = {7},
  number = {3},
  pages = {12:1--12:32},
  year = {2019},
  doi = {10.1145/3355902}
}

@unpublished{CSV26,
  author = {Cookson, Benjamin and Shah, Nisarg and Verma, Paritosh},
  title = {Fair and Efficient Balanced Allocations for Additive Valuations},
  note = {Manuscript},
  year = {2026},
  url = {https://www.cs.toronto.edu/~nisarg/papers/balanced-ef1-fpo.pdf}
}

@article{DFHM24,
  author = {Deligkas, Argyrios and Fearnley, John and Hollender, Alexandros and Melissourgos, Themistoklis},
  title = {Pure-Circuit: Tight Inapproximability for {PPAD}},
  journal = {Journal of the ACM},
  volume = {71},
  number = {5},
  pages = {31:1--31:48},
  year = {2024},
  doi = {10.1145/3678166},
  url = {https://arxiv.org/abs/2209.15149}
}

@inproceedings{EPS22,
  author = {Ebadian, Soroush and Peters, Dominik and Shah, Nisarg},
  title = {How to Fairly Allocate Easy and Difficult Chores},
  booktitle = {Proceedings of the 21st International Conference on Autonomous Agents and Multiagent Systems (AAMAS)},
  pages = {372--380},
  year = {2022},
  url = {https://arxiv.org/abs/2110.11285}
}

@article{GHLT23,
  author = {Gafni, Yotam and Huang, Xin and Lavi, Ron and Talgam-Cohen, Inbal},
  title = {Unified Fair Allocation of Goods and Chores via Copies},
  journal = {ACM Transactions on Economics and Computation},
  volume = {11},
  number = {3--4},
  pages = {10:1--10:27},
  year = {2023},
  doi = {10.1145/3618116},
  url = {https://arxiv.org/abs/2109.08671}
}

@inproceedings{GM26,
  author = {Garg, Jugal and Murhekar, Aniket},
  title = {Computing Epistemic {EF1} and {P}areto-Optimal Allocations of Indivisible Chores},
  booktitle = {Proceedings of the 35th International Joint Conference on Artificial Intelligence (IJCAI)},
  pages = {3427--3435},
  year = {2026},
  doi = {10.24963/ijcai.2026/381}
}

@inproceedings{GMQ22,
  author = {Garg, Jugal and Murhekar, Aniket and Qin, John},
  title = {Fair and Efficient Allocations of Chores under Bivalued Preferences},
  booktitle = {Proceedings of the 36th AAAI Conference on Artificial Intelligence (AAAI)},
  pages = {5043--5050},
  year = {2022},
  doi = {10.1609/aaai.v36i5.20436}
}

@inproceedings{GMQ23,
  author = {Garg, Jugal and Murhekar, Aniket and Qin, John},
  title = {New Algorithms for the Fair and Efficient Allocation of Indivisible Chores},
  booktitle = {Proceedings of the 32nd International Joint Conference on Artificial Intelligence (IJCAI)},
  pages = {2710--2718},
  year = {2023},
  doi = {10.24963/ijcai.2023/302},
  url = {https://arxiv.org/abs/2212.02440}
}

@inproceedings{GMQ24,
  author = {Garg, Jugal and Murhekar, Aniket and Qin, John},
  title = {Weighted {EF1} and {PO} Allocations with Few Types of Agents or Chores},
  booktitle = {Proceedings of the 33rd International Joint Conference on Artificial Intelligence (IJCAI)},
  pages = {2799--2806},
  year = {2024},
  doi = {10.24963/ijcai.2024/310}
}

@inproceedings{GMQ25,
  author = {Garg, Jugal and Murhekar, Aniket and Qin, John},
  title = {Constant-Factor {EFX} Exists for Chores},
  booktitle = {Proceedings of the 57th Annual ACM Symposium on Theory of Computing (STOC)},
  pages = {1580--1589},
  year = {2025},
  doi = {10.1145/3717823.3718305},
  url = {https://arxiv.org/abs/2407.03318}
}

@misc{Divisible26,
  author = {Shah, Nisarg},
  howpublished = {Manuscript},
  title = {Computing Fair and Efficient Allocations of Divisible Chores and Mixed Manna},
  year = {2026},
  url = {https://www.cs.toronto.edu/~nisarg/papers/ef-po-divisible.pdf}
}

@misc{Goods26,
  author = {{Dupr{\'e} la Tour}, Max and Igarashi, Ayumi and Mahara, Ryoga and Meunier, Fr{\'e}d{\'e}ric and Shah, Nisarg and Viswanathan, Vignesh},
  howpublished = {Manuscript},
  title = {Computing Fair and Efficient Allocations of Indivisible Goods},
  year = {2026},
  url = {https://hexagonmath.org/pdf/2612.00331v2}
}

@inproceedings{LQT24,
  author = {Lock, Edwin and Qiu, Zephyr and Teytelboym, Alexander},
  title = {The Computational Complexity of the Housing Market},
  booktitle = {Proceedings of the 17th International Symposium on Algorithmic Game Theory (SAGT)},
  series = {Lecture Notes in Computer Science},
  volume = {15156},
  pages = {541},
  publisher = {Springer},
  year = {2024},
  url = {https://www.edwinlock.com/pdfs/housing-market.pdf}
}

@inproceedings{MaharaChores,
  author = {Mahara, Ryoga},
  title = {Existence of Fair and Efficient Allocation of Indivisible Chores},
  booktitle = {Proceedings of the 37th Annual ACM-SIAM Symposium on Discrete Algorithms (SODA)},
  pages = {6742--6766},
  year = {2026},
  doi = {10.1137/1.9781611978971.242},
  url = {https://arxiv.org/abs/2507.09544}
}

@misc{Mur26,
  author = {Murhekar, Aniket},
  title = {A Polynomial-Time Algorithm for Constant-Factor {EFX} Allocations of Chores},
  howpublished = {arXiv:2611.21387},
  year = {2026},
  url = {https://arxiv.org/abs/2611.21387}
}

@misc{Ope26,
  author = {{OpenAI}},
  title = {Strongly Polynomial Linear Programming},
  howpublished = {OpenAI Math Release preprint},
  year = {2026},
  month = nov,
  note = {November 24 edition},
  url = {https://github.com/openai/math/blob/main/preprints/Strongly-polynomial-linear-programming-November-24-2026/paper.pdf}
}

@article{Pap94,
  author = {Papadimitriou, Christos H.},
  title = {On the Complexity of the Parity Argument and Other Inefficient Proofs of Existence},
  journal = {Journal of Computer and System Sciences},
  volume = {48},
  number = {3},
  pages = {498--532},
  year = {1994},
  doi = {10.1016/S0022-0000(05)80063-7}
}

@misc{QFLLC26,
  author = {Qin, Genjie and Fang, Qizhi and Li, Minming and Liu, Wenjing and Chen, Xin},
  title = {Polynomial-Time Approximate {EFX} for Chores via Flow and Matching},
  howpublished = {arXiv:2611.07468},
  year = {2026},
  url = {https://arxiv.org/abs/2611.07468}
}

@article{ST93,
  author = {Shmoys, David B. and Tardos, {\'E}va},
  title = {An Approximation Algorithm for the Generalized Assignment Problem},
  journal = {Mathematical Programming},
  volume = {62},
  number = {1--3},
  pages = {461--474},
  year = {1993},
  doi = {10.1007/BF01585178}
}

@inproceedings{CES25,
  author = {Cookson, Benjamin and Ebadian, Soroush and Shah, Nisarg},
  title = {Constrained Fair and Efficient Allocations},
  booktitle = {Proceedings of the 39th AAAI Conference on Artificial Intelligence (AAAI)},
  volume = {39},
  pages = {13718--13726},
  year = {2025},
  doi = {10.1609/aaai.v39i13.33499},
  url = {https://arxiv.org/abs/2411.00133}
}

@misc{Frontier26,
  author = {Shah, Nisarg},
  howpublished = {Manuscript},
  title = {The Surprising Frontier of Fairness and Efficiency for Mixed Manna},
  year = {2026},
  url = {https://www.cs.toronto.edu/~nisarg/papers/ixef1-fpo.pdf}
}

@misc{GM25,
  author = {Garg, Jugal and Murhekar, Aniket},
  title = {Existence of 2-{EFX} Allocations of Chores},
  howpublished = {arXiv:2507.19461},
  year = {2025},
  url = {https://arxiv.org/abs/2507.19461}
}

@inproceedings{SHS23,
  author = {Shoshan, Hila and Hazon, Noam and Segal-Halevi, Erel},
  title = {Efficient Nearly-Fair Division with Capacity Constraints},
  booktitle = {Proceedings of the 22nd International Conference on Autonomous Agents and Multiagent Systems (AAMAS)},
  pages = {206--214},
  year = {2023},
  url = {https://www.ifaamas.org/Proceedings/aamas2023/pdfs/p206.pdf}
}

@inproceedings{WCN26,
  author = {Wang, Yuanyuan and Chen, Xin and Nong, Qingqin},
  title = {The Fairness of Maximum {N}ash Social Welfare Under Matroid Constraints and Beyond},
  booktitle = {Proceedings of the 20th Conference on Web and Internet Economics (WINE)},
  pages = {172--189},
  year = {2026},
  doi = {10.1007/978-3-032-08560-3_10},
  url = {https://arxiv.org/abs/2411.01462}
}

@misc{MS26,
  author = {Mackenzie, Simon and Suzuki, Mashbat},
  title = {When One Good Is Not Enough: {EF1} and {Pareto} Optimality Are Not Compatible for Submodular Valuations},
  year = {2026},
  howpublished = {arXiv:2607.17811},
  url = {https://arxiv.org/abs/2607.17811}
}

@misc{BV26,
  author = {Barman, Siddharth and Verma, Paritosh},
  title = {Introspectively Envy-Free and Efficient Allocation of Indivisible Mixed Manna},
  year = {2026},
  howpublished = {arXiv:2509.18673},
  url = {https://arxiv.org/abs/2509.18673}
}

@article{WZZ25,
  author = {Wu, Xiaowei and Zhang, Cong and Zhou, Shengwei},
  title = {Weighted {EF1} Allocations for Indivisible Chores},
  journal = {Artificial Intelligence},
  volume = {347},
  pages = {104386},
  year = {2025},
  doi = {10.1016/j.artint.2025.104386},
  url = {https://arxiv.org/abs/2301.08090}
}

@inproceedings{SHY24,
  author = {Springer, Max and Hajiaghayi, MohammadTaghi and Yami, Hadi},
  title = {Almost Envy-Free Allocations of Indivisible Goods or Chores with Entitlements},
  booktitle = {Proceedings of the 38th AAAI Conference on Artificial Intelligence (AAAI)},
  pages = {9901--9908},
  year = {2024},
  doi = {10.1609/aaai.v38i9.28851},
  url = {https://arxiv.org/abs/2305.16081}
}
\endgroup

\clearpage
\section*{\centering Appendix}
\appendix
\section{Membership and Unequal Entitlements}\label{sec:membership}

Let $B_i$ be the positive rational entitlement of agent $i$. An allocation $X$ is \emph{weighted EF1} (WEF1) if $c_i^{-1}(X_i)/B_i\le c_i(X_j)/B_j$ for all $i,j$. It is \emph{weighted price-EF1}~\citep{WZZ25} at prices $p$ if $p^{-1}(X_i)/B_i\le p(X_j)/B_j$ for all $i,j$. Equal entitlements recover EF1 and price-EF1, respectively.

\begin{theorem}\label{thm:weighted-chores}
For indivisible chores with additive costs, each of the following problems is \ppad-complete, both for equal entitlements and when positive rational entitlements are given as input.
\begin{enumerate}[label=(\roman*)]
\item Compute a WEF1 and fPO allocation.
\item Compute an allocation and supporting prices at which it is weighted price-EF1.
\end{enumerate}
\end{theorem}

At supporting prices, $w_i c_i^{-1}(X_i)=p^{-1}(X_i)$ and $p(X_j)\le w_i c_i(X_j)$. Since support also implies fPO, every solution to (ii) gives a solution to (i). Hardness of both problems follows from \Cref{prop:robust} with $k=1$ and equal entitlements. It remains to prove membership for (ii).

We adapt the least-earner construction of \citet{MaharaChores}, who also proved that weighted EF1 and fPO allocations exist. Normalize the entitlements so that $\min_i B_i=1$. We seek one price vector and $n$ supported allocations such that each agent $i$ is a least earner in one of them, meaning that she minimizes $p(X_i)/B_i$. The union of their assigned edges should be a forest. We first show how to find this list using finite precision, then combine the witnesses by moving chores along their assigned edges. In particular, the prices used for the final allocation certify exact fPO for the original costs.

\paragraph{A finite family of linear programs.}
As in \Cref{sec:prelim}, set aside chores with a zero cost and restore them at price zero. The cases of one agent or no remaining chores are immediate. Scale costs to positive integers and let $C=\max_{i,g}c_{ig}$. Put $\ell=1/(4nC)$. For a positive cost matrix $D$ and a list of $n$ allocations $X^1,\ldots,X^n$, consider the following constraints on multipliers and prices.
\begin{align}
  &\sum_i w_i=1,\quad w_i\ge\ell,\quad 0\le p_g\le w_iD_{ig}
       &&\text{for all }i,g, \nonumber\\
  &p_g=w_iD_{ig}
       &&\text{if }g\in X^r_i\text{ for some }r,\label{eq:tight}\\
  &p(X^r_r)/B_r\le p(X^r_i)/B_i
       &&\text{for all }r,i. \nonumber
\end{align}
Allow an additive error $e\ge0$ on each upper price bound, each side of each tightness equality, and each least-earner inequality. Minimize $e$.

\begin{lemma}\label{lem:gap}
Given rational $D$ and the entitlements, one can compute a positive dyadic $\rho(D)$ of polynomial bit length such that for every list of allocations, feasibility with $e<\rho(D)$ implies feasibility with $e=0$.
\end{lemma}
\begin{proof}
Clear denominators, including those of the $1/B_i$. The number of variables after adding slacks and the magnitudes of all integer coefficients and right-hand sides admit uniform bounds $q$ and $U\ge1$ of polynomial bit length, with $q$ polynomial. The program has a feasible point at sufficiently large error and a basic optimum. If the optimum is positive, it is at least $1/(q!U^q)$ by Cramer's rule. Take a smaller dyadic.
\end{proof}

\paragraph{Breaking cycles.}
Choose rational costs $c_{ig}\le D_{ig}\le c_{ig}+\rho(c)/2$, with $D_{ig}\le2C$, such that the alternating products on every simple bipartite cycle differ. Here is a deterministic construction. Number the entries by $k=0,\ldots,nm-1$ and multiply entry $k$ by $1+2^k t$. On a cycle, the difference of the two products is a nonzero integer polynomial in $t$. If the constants coincide, the linear coefficients differ by uniqueness of binary expansion. Each coefficient has absolute value at most $B'=2[C(1+2^{nm})]^n$ by evaluation of the two products at one. Take a positive dyadic $t<1/(4B')$ small enough for the required entrywise bound. The first nonzero term dominates the tail, and the bit length is polynomial.

Any zero-error solution for $D$ makes the union of the assigned edges a forest, since a tight cycle would equate the alternating products. The same solution has error at most $\rho(c)/2$ for $c$ because $w_i\le1$. Thus \Cref{lem:gap} recovers a zero-error solution for $c$ on the same list. Additional tight edges at $c$ can be ignored.

\paragraph{A finite Sperner reduction.}
We use the cubical version of Sperner's problem, which belongs to \ppad{} \citep{Pap94}, with the boundary convention of \citet{LQT24}. On $[0,1]^{n-1}$ with a Kuhn triangulation of mesh $1/L$, the labels are $1,\ldots,n$. Label $i<n$ is forbidden on $v_i=0$ and label $n$ is forbidden when any coordinate is one. The task is to find a simplex bearing all labels.

For a grid vertex $v$ put $s=\sum_{i<n}v_i$, $u_i=v_i/\max(1,s)$ for $i<n$, and $u_n=1-\sum_{i<n}u_i$. Set $w_i=\ell+(1-n\ell)u_i$. Assign each chore deterministically to a minimizer of $w_iD_{ig}$, breaking ties by index. Label the vertex by an agent minimizing $p(X_i)/B_i$ in the resulting allocation $X$. If some $u_i=0$, choose an agent with largest $u_i$ as the label. Break any remaining ties by index. Indeed, this agent has multiplier at least $1/n$, whereas the zero coordinate offers weighted cost at most $2C\ell<1/n$ on every chore. Hence the chosen agent earns zero. This rule respects both boundary conditions and is computable in polynomial time.

In a fully labeled simplex, take $X^r$ to be the allocation at the vertex labeled $r$. Use the multipliers and prices of any one vertex as a candidate common solution for $D$. Between two vertices of this simplex, $w_i$ changes by at most $n/L$ by the formula above, and each price changes by at most $2Cn/L$. Hence the tightness errors are at most $4Cn/L$ and, since $B_i\ge1$ for all $i$, the least-earner errors are at most $4mCn/L$. Choose a power of two $L>4(m+1)Cn/\rho(D)$. Its bit length is polynomial. By \Cref{lem:gap} and the preceding perturbation argument, we can solve \Cref{eq:tight} exactly for $c$, with a forest of used edges.

\paragraph{Combining the witnesses.}
At the recovered prices put $h=\max_r p(X^r_r)/B_r$. Start from a maximizing witness $S$, so $p(S_i)\ge hB_i$ for every $i$. All degree-one chores incident to agent $i$ in the union forest belong to $X^i_i$, and thus have total price at most $hB_i$. Form a second allocation $Y$ by assigning these chores to their unique owners and each remaining chore to a distinct incident agent. To see that this is possible, root each tree at an agent and give each non-leaf chore to one of its children. Thus $p^{-1}(Y_i)\le hB_i$ for all $i$.

If some current bundle $S_i$ has $p^{-1}(S_i)>hB_i$, then $S_i\not\subseteq Y_i$ by monotonicity of trimmed price. Move any chore of $S_i\setminus Y_i$ to its owner in $Y$. The sender retains more than $hB_i$, and the recipient only gains. Each move places one chore permanently, so at most $m$ moves suffice. At termination, $p^{-1}(S_i)/B_i\le h\le p(S_j)/B_j$ for all $i,j$, and every assigned edge is supported. This proves \Cref{thm:weighted-chores} and, in particular, the membership assertion of \Cref{thm:main}.

\section{Mixed Manna}\label{sec:mixed}

In this appendix agent $i$ has a rational value $v_{ig}$ of arbitrary sign for each item $g$, and $v_i(S)=\sum_{g\in S}v_{ig}$. An allocation $A=(A_1,\ldots,A_n)$ partitions the items, and $B_i>0$ is the entitlement of agent $i$. An allocation is fPO if no fractional allocation gives every agent at least her utility and some agent more. At multipliers $\lambda_i>0$, each item $g$ has signed price $p_g=\max_i\lambda_iv_{ig}$, and $p(S)=\sum_{g\in S}p_g$. An allocation is \emph{supported} by $\lambda$ if every item goes to an agent attaining this maximum. A supported allocation maximizes $\sum_i\lambda_iv_i(x_i)$ over fractional allocations $x$ and is therefore fPO. An allocation is \emph{weighted EF$[1,1]$} if for all $i,j$, deleting at most one item from each of $A_i$ and $A_j$ yields bundles $S$ and $T$ with $v_i(S)/B_i\ge v_i(T)/B_j$. This is the weighted version of EF$[1,1]$~\citep{SHS23}. For goods alone or for chores alone, this is weighted EF1. Replacing $v_i$ by $p$ gives \emph{weighted price-EF$[1,1]$}, which implies weighted EF$[1,1]$ under support since $\lambda_iv_i(S)=p(S)$ and $\lambda_iv_i(T)\le p(T)$. IXEF1~\citep{Frontier26}, the conjunction of the IEF1 and XEF1 criteria of \citet{BV26}, requires, for every envy comparison, that the envy can be eliminated by adding one item to or deleting one item from the envying bundle, and separately by adding one item to or deleting one item from the envied bundle.

\begin{theorem}\label{thm:mixed}
For indivisible mixed manna with additive valuations, each of the following problems is \ppad-complete.
\begin{enumerate}[label=(\roman*)]
\item Compute a weighted EF$[1,1]$ and fPO allocation, both for equal entitlements and when positive rational entitlements are given as input.
\item When each item is strictly liked by all agents or strictly disliked by all agents, compute an allocation and multipliers supporting it at which it is weighted price-EF$[1,1]$, both for equal entitlements and when positive rational entitlements are given as input.
\item Compute an IXEF1 and fPO allocation.
\end{enumerate}
\end{theorem}

\paragraph{Hardness.}
In instances of chores with positive costs, every item is strictly disliked by all agents and weighted EF$[1,1]$ reduces to EF1 for equal entitlements. Thus \Cref{prop:robust} with $k=1$ gives \ppad-hardness of (i) and (ii). IXEF1 implies EF1 when all items are chores, which gives \ppad-hardness of (iii). Hardness persists when items of both signs are required. Add one good of value $1/2$ to every agent in the integer-cost instances of \Cref{prop:robust}. Restriction to the chores preserves fPO, and the good helps any EF$[1,1]$ comparison by at most $1/2$. Integrality therefore gives EF1 on the chores. The same argument applies to the introspective half of IXEF1, which permits adding one item to the envying bundle or deleting one from it.

\paragraph{Membership.}
Membership of (iii) in \ppad{} is proved by \citet{Frontier26}, as is membership of (i) for equal entitlements, via~\citep{CSV26}. Since every solution to (ii) is a solution to (i) on its instances, it remains to prove membership of (i) for arbitrary signs and of (ii). We combine the separate price lists and the computational KKM lemma of \citet{CSV26} with the correction for large multiplier ratios of \citet{Frontier26}.

\paragraph{Labels.}
For a bundle $A_i$, let $P^+_i$ and $P^-_i$ be the sums of the positive prices and of the magnitudes of the negative prices in $A_i$, respectively, and let $\pi^+_i$ and $\pi^-_i$ be the corresponding maxima, including zero. Put
\[
 L_i(A)=(P^+_i-\pi^+_i-P^-_i)/B_i,\qquad U_i(A)=(P^+_i-P^-_i+\pi^-_i)/B_i .
\]
For $i\ne j$ let $r_{ij}$ be the minimum of $v_i(T)/B_j-v_i(S)/B_i$ over the allowed deletions. For the price problem take $r_{ij}=L_j-U_i$. In either case a violation at a supported allocation implies $U_i<L_j$.

Let $V$ and $\nu$ be the largest and smallest nonzero absolute values of the $v_{ig}$, handling the all-zero instance directly. Set $\kappa=2V/\nu$, $\Gamma=\kappa^n$, and $\eta=1/(4n(\Gamma+\kappa))$. For $w$ in the unit simplex take $\lambda_i=w_i+\eta$ and define flows
\[
 E_{ij}=\min\{(r_{ij})_+,(\kappa\lambda_j-\lambda_i)_+\},
 \qquad K_{ij}=(\lambda_j-\Gamma\lambda_i)_+ .
\]
Under support, $E_{ij}>0$ exactly when $r_{ij}>0$. Indeed, if $\lambda_i\ge\kappa\lambda_j$, agent $i$ owns nothing she dislikes and $j$ owns nothing $i$ likes. Under strict common signs this also rules out price envy. Let $d_i$ be the outgoing minus the incoming flow of $E+K$ at agent $i$. Even without support, if $w_i=0$ then $d_i\ge1-n\Gamma\eta-(n-1)\kappa\eta>0$. Since the divergences sum to zero, a minimizer lies in the support of $w$.

\paragraph{Witnesses.}
For each agent, list the positive prices in her bundle and, separately, the magnitudes of negative prices, both in decreasing order and padded with zeros. Let $\Phi$ sum the top-$k$ sums of all these lists over $1\le k\le m$. Maximize
\[
 \sum_i\lambda_i v_i(A_i)+\mu\Phi(A,p)
\]
for a small rational $\mu>0$ specified below. This is a maximum-weight matching assigning each item to a slot of its sign and rank $k$ at an agent $i$, with weight $\lambda_i v_{ig}+\mu(m+1-k)|p_g|$. The sign is fixed by $\max_i v_{ig}$, and zero-price items can be assigned separately to maximizing agents. Label $w$ by a minimum-divergence agent of a maximizing allocation.

Across any two maximizers each corresponding pair of lists interlaces, meaning that entry $k+1$ of either is at most entry $k$ of the other. We adapt the rounding argument of \citet{CSV26}. Average the two assignment matrices and round each incidence and each agent's count in every prefix of each sign to its floor or ceiling, ordering items by decreasing price magnitude within each sign. This is integral flow rounding, with a unit supply at each item and a chain for each agent and sign entered at the item's rank, so the chain arcs carry the prefix counts. Subtract the rounding from the original sum to get the complementary allocation. At every positive threshold, the two new counts above threshold split the old total as evenly as possible. Thus every paired top-$k$ sum weakly increases, by integrating the counts truncated at $k$ over thresholds. A difference of two or more on any interval of positive length gives a strict increase for some $k$, impossible since total linear welfare is unchanged. This proves interlacing.

The computational KKM lemma of \citet{CSV26} now gives a common point and a maximizing allocation $A^h$ with minimizing label $h$ for every $h$, using one \ppad{} oracle call. Indeed, fix the price maximizers, price orders, matching and branches of all flow formulas. The corresponding inequalities, the minimum-divergence condition and a matching dual certificate with equality of objectives are linear with polynomial size and coefficient lengths independent of query precision. These certify the required witness at every point of their projection.

\paragraph{Exact support and selection.}
Retain the discrete choices and constraints for prices, flows and minimizing labels, dropping the matching certificate. Impose interlacing of the fixed lists by their entrywise linear comparisons. Minimize a common $0\le\tau\le1$ subject also to $0\le p_g-\lambda_i v_{ig}\le\tau$ for each assigned edge of each witness. Choose $\mu$ beforehand so that $2nm^2(1+\eta)V\mu$ is below the Cramer bound for a positive optimum, as in the proof of \Cref{lem:gap}. This takes polynomial bit length since the recovery program is independent of $\mu$. At the common point, comparison with a welfare maximizer bounds each witness's welfare loss by this quantity. Each assigned-edge slack is nonnegative and bounded by that loss, so the optimum is zero.

Interlacing gives $P^+_i(A)-\pi^+_i(A)\le P^+_i(A')$ and $P^-_i(A')-\pi^-_i(A')\le P^-_i(A)$ for every two recovered witnesses $A,A'$. Thus $L_i(A)\le U_i(A')$. Choose $\beta_i$ common to all intervals $[L_i(A),U_i(A)]$. This is where arbitrary entitlements are accommodated, since all endpoints for agent $i$ are divided by the same $B_i$. Every positive $E_{ij}$ implies $\beta_i\le U_i<L_j\le\beta_j$. Consequently the union of violation arcs is acyclic. Adding the correction arcs preserves acyclicity, since $\lambda_j/\lambda_i>1/\kappa$ on every violation arc and $\lambda_j/\lambda_i>\kappa^n$ on every correction arc, whereas the ratios around a cycle multiply to one. A source $h$ has nonnegative divergence in its own witness $A^h$, where it minimizes divergence. All divergences there vanish, so acyclicity forces every flow to vanish. This proves membership of (i) and (ii).

\paragraph{Strict common signs.}
The price problem in (ii) can have no solution without strict common signs. Take two goods worth $2$ each to agent 1 and $-1$ each to agent 2, and a chore worth $-1$ to both. Support forces both goods to agent 1 at price $2\lambda_1$ each. The chore's price has magnitude at most $\lambda_1$, so even after the two deletions agent 2's bundle has nonpositive price while agent 1's has positive price. For nonnegative goods the same obstruction arises with just the two goods and zero values for agent 2.

\section{Further Hardness Results for Chores}\label{sec:variants}
We prove \Cref{prop:many,prop:near} by varying the reduction in \Cref{sec:hard}. The first permits many deletions. The second makes the costs of all agents for each chore nearly identical, and its construction also yields hardness for goods with copies in \Cref{sec:copies}. The restrictions in the two propositions are separate.

\subsection{Comparisons between every pair of groups}\label{sec:equations}

We modify \Cref{sec:circuit} to allow comparisons between every pair of groups. In both constructions there are $d$ indices, consisting of the nodes of a nonempty \pure{} instance and the reference index $0$. We will recover $x\in[0,4]^d$. Unlike in \Cref{sec:circuit}, $x_0$ need not be zero. For $i>0$ set $y_i=x_i-x_0$, $z_i=\clip(y_i)$, and use the same affine functions $Q_i$ as in \Cref{sec:circuit}. Put $\tau=2^{-11}$, $R_0=0$, and
\[
              R_i=y_i-\clip(y_i)+\tau(y_i-Q_i(y))\quad (i>0).
\]
If $|R_i|\le\tau/16$ for all $i$, the decoding of \Cref{lem:decode} applies. Indeed, $|Q_i(y)|\le35$, so $|y_i-z_i|\le(39+1/16)\tau<1/50$. The projection identity used there gives $|z_i-\clip(Q_i(z))|\le1/16+8/50<1/4$.

Write $\bar x=\sum_i x_i/d$. We use a common offset $B$, equal to $16$ in \Cref{sec:many} and $8$ in \Cref{sec:near}. Put
\begin{equation}\label{eq:fi-pairs}
                 f_i(x)=B+x_i-\bar x+R_i/d .
\end{equation}

\begin{lemma}\label{lem:monotone-pairs}
There are rational piecewise-linear functions $\phi_{ij}$ and constants $b_i\ge B-7$ such that
\[
          f_i(x)=b_i+\sum_{j\ne i}\phi_{ij}(x_i-x_j),
          \qquad \phi_{ij}(-4)=0,\qquad
          b_i+\sum_{j\ne i}\phi_{ij}(4)\le B+7.
\]
All slopes are multiples of $\tau/d$ in $[1/(2d),3/d]$ and the breakpoints are integral. If $x_a-x_b\ge4-\zeta$ for $0\le\zeta\le1/2$, then $R_a-R_b>2$.
\end{lemma}
\begin{proof}
As in \Cref{lem:sum}, fix $i$ and write $t_j=x_i-x_j$. For $i>0$ substitute $y_i=t_0$ and $y_u=t_0-t_u$. In $df_i$, each slope starts at one. The term $t_0-\clip(t_0)$ adds either zero or one to the slope in $t_0$. The affine term changes each slope by at most $9\tau$. Row zero uses only the initial slopes. Subtract the value at $-4$ from each univariate term and add the constants to $b_i$. The two corners with all $t_j=-4$ or all $t_j=4$ for $j\ne i$ are realized on the cube. Since $|R_i|<5$ and $d\ge2$, both corner values are in $[B-7,B+7]$.

Set $y_0=z_0=0$. We have $y_a-y_b\ge4-\zeta$, $z_a-z_b\le1$, and the two affine corrections have absolute value at most $39\tau$ each, including a zero correction for the reference. Thus $R_a-R_b\ge3-\zeta-78\tau>2$.
\end{proof}

Set $\eta=2^{-22}/d$. The difference identity
\begin{equation}\label{eq:cancel-pairs}
                   f_i(x)-f_j(x)-(x_i-x_j)=(R_i-R_j)/d
\end{equation}
shows that it suffices to prove, for every ordered pair of distinct indices,
\begin{equation}\label{eq:goal-pairs}
                  f_i(x)\le f_j(x)+(x_i-x_j)+29\eta .
\end{equation}
Indeed, comparing with the reference in both directions gives $|R_i|\le29d\eta<\tau/16$ for every $i$.

\subsection{Hardness with a growing deletion budget}\label{sec:many}

For \Cref{prop:many} take $B=16$. Allowing a fourth cost lets us give every agent two costs for each size of chore, or three tiny costs and one large cost. All agents then approximately agree on each chore. In particular, we can bound the size of bundles by a direct envy comparison. This allows much smaller populations than in \Cref{sec:construct}, which matters because the deletion budget is a function of the size of the constructed instance.

\paragraph{Parameters and agents.}
Fix a positive integer $k$ as the deletion budget. Put
\[
 \mathcal T=\{-4,-4+\eta,\ldots,4,4+\eta\},\qquad
 T=d(d-1)|\mathcal T|,\qquad
 \gamma=\frac{\eta}{2^{22} k d^3},\qquad \delta=\gamma\eta .
\]
For each group $i$ there are $G$ ordinary agents $A_i$ and $R$ auxiliary agents $C_i$, called collectors. For each ordered pair $i\ne j$ and $t\in\mathcal T$ there is a comparison agent $F_{ijt}$. The numbers of agents and the number $L$ of large chores per group are determined by
\[
 G=\frac{1024(T+1)}{\delta},\qquad R=100d\gamma G,\qquad
 L=k(dR+T)+1,\qquad n=d(G+R)+T .
\]
Split $C_i$ equally into $8/\eta$ sets $C_{i,r}$, one for each $r=-4+\ell\eta$ with $\ell=1,\ldots,8/\eta$. All counts are integers. We use $3T/G<\delta/100$ and $dL/G<\eta/1000$, both immediate from the formulas. In particular $L$ exceeds the combined capacity of all auxiliary agents, including comparison agents, once we prove that nobody holds more than $k$ large chores.

\paragraph{Costs.}
Every chore has nominal cost $10$ (large) or $\mu=\delta\tau/(kd)$ (tiny). A block of mass $b$ consists of $b/\mu$ explicitly listed tiny chores. Create the following chores for each $i$.
\begin{itemize}
\item $L$ large chores of group $i$.
\item A personal block of mass one for each agent of $A_i$.
\item A common block of mass $\gamma G b_i$.
\item For each $j\ne i$ and each $r$ as above, a signal block $(i,j,r)$ of mass $\gamma G\big(\phi_{ij}(r)-\phi_{ij}(r-\eta)\big)$.
\end{itemize}
All masses are multiples of $\mu$, since the slopes in \Cref{lem:monotone-pairs} are multiples of $\tau/d$, the breakpoints are on the grid, and $b_i$ is a multiple of $\tau/d$.

\paragraph{Four costs per agent.}
Actual cost equals nominal cost times $1+\gamma a_{Ug}$. The following rules specify the penalty $a_{Ug}$ for agent $U$ on chore $g$.
\begin{itemize}
\item An ordinary agent in $A_i$ has penalty zero on the large chores of $i$, her own personal block, the common block of $i$, and all signal blocks $(i,j,r)$. Her penalty is four everywhere else.
\item A collector in $C_{j,r}$ has penalty zero on the large chores of $j$ and $-r$ on all signal blocks $(i,j,r)$ with these $j,r$. Her penalty is $64$ everywhere else.
\item Agent $F_{ijt}$ has penalty zero on the common block of $i$ and $t$ on all personal blocks of $j$. Her penalty is $64$ everywhere else.
\end{itemize}
Thus ordinary agents and collectors have at most two costs at each size. A comparison agent has one large cost and at most three tiny costs. The total number of distinct costs in the instance can grow. For each fixed chore, the ratio of largest to smallest cost is at most $(1+64\gamma)/(1-4\gamma)$.

\paragraph{Bounds on individual workloads.}
Take any $(1+\delta)$-EF$k$ allocation $X$ admitting no improvement as in \Cref{eq:weak}. This includes every EF$k$ and fPO allocation. Let $s_U$ denote the nominal mass of the tiny chores held by $U$.

\begin{lemma}\label{many:capacity}
Every agent has at most $k$ large chores and $s_U\le3$. Any agent without a large chore has $s_U\ge1/2$.
\end{lemma}
\begin{proof}
The total mass of personal chores is $dG$, and that of the common and signal chores together is at most $23dG\gamma$ by \Cref{lem:monotone-pairs}. At least $dG-dL$ ordinary agents hold no large chore. One has tiny mass at most $(1+23\gamma)G/(G-L)<1.1$. Comparison toward her rules out keeping even one large chore after deletion, since it would cost at least $10(1-4\gamma)$. It also gives
\[
       (1-4\gamma)(s_U-k\mu)\le(1+\delta)(1+64\gamma)1.1 ,
\]
which gives the upper bound. Conversely some agent has tiny mass at least $dG/n>0.9$. Her comparison toward any agent without a large chore gives the lower bound, since $k\mu\le\delta$.
\end{proof}

\paragraph{From approximate efficiency to comparisons.}
Write the cost to $U$ of chore $g$ as $b_g(1+\gamma a_{Ug})$, where $b_g\in\{10,\mu\}$ is its nominal cost and $-4\le a_{Ug}\le64$. Put $\xi=\eta/100$.

\begin{lemma}\label{many:scores}
One can compute coordinates $x_U$ in polynomial time such that, writing $x_i=\max_{U\in A_i}x_U$, all group coordinates lie in $[0,4]$ and
\begin{equation}\label{many:eq:scores}
      x_U-a_{Ug} \ \ge\ x_V-a_{Vg}-2\xi
           \qquad(g\in X_U,\ \text{all }V).
\end{equation}
\end{lemma}
\begin{proof}
The compact convex set of attainable fractional cost vectors is disjoint from the open lower orthant defined by \Cref{eq:weak}. Separation gives nonnegative weights, normalized to $\max_U w_U=1$, satisfying
\[
       \sum_g \min_U w_Uc_{Ug}
               \ge (1-n^{-4})\sum_U w_U c_U(X_U).
\]
These weights are found by a linear program using lower bounds on the minima and the normalization $\sum_U w_U=1$, followed by rescaling. The total cost of $X$ is at most $(1+64\gamma)(10dL+dG+23dG\gamma)<2n$. Hence the sum of all excess bids over their respective minima is at most $2/n^3$.

For each assigned chore divide this bound by its nominal cost. The resulting error is at most $2/(n^3\mu)<\delta/1000$, since $n\delta\ge1024$, $kd\le1/\delta$, and $\mu\ge\tau\delta^2$. Every agent holds a chore by \Cref{many:capacity}. Comparing the bid of a weight-one agent on her chore with a minimum-weight bid gives $\min_U w_U\ge1-70\gamma$.

Set $x_U=(1-w_U)/\gamma\in[0,70]$ for now. Since
\[
   w_U(1+\gamma a_{Ug})
       =1+\gamma(a_{Ug}-x_U)-\gamma^2x_Ua_{Ug},
\]
the score $x_U-a_{Ug}$ of a recipient is within $\eta/1000+2\cdot70\cdot64\gamma<\xi$ of the maximum. Shift all coordinates by the same constant so the smallest group maximum is zero. If another group maximum exceeded $4+\xi$, an agent attaining that maximum would beat every ordinary agent in a group with maximum zero by more than $\xi$ on every chore, since all ordinary penalties lie in $[0,4]$. This contradicts \Cref{many:capacity}. Finally truncate ordinary coordinates above four to four. This decreases each by at most $\xi$ and proves \Cref{many:eq:scores}.
\end{proof}

\begin{lemma}\label{many:weights}
For each $j,r$ the largest coordinate in $C_{j,r}$ is in $[x_j-2\xi,x_j+2\xi]$. Every $F=F_{ijt}$ satisfies $x_F\le x_i+2\xi$.
\end{lemma}
\begin{proof}
The highest ordinary score on a large chore of group $j$ is $x_j$. No auxiliary agent can score above $x_j+2\xi$, as that would force all $L$ chores to auxiliary agents, contradicting \Cref{many:capacity}. This gives the collector upper bound. Similarly the highest ordinary score on the common block of $i$ is $x_i$. The block has mass at least $9\gamma G$.

If $F$ scored above $x_i+2\xi$ on this block, all of it would go to auxiliary agents. Collectors have coordinate at most $4+2\xi$ and penalty $64$ there, so cannot win. Comparison agents can absorb at most $3T<9\gamma G$. This proves the bound on $F$. In particular no agent can ever win with penalty $64$, as every coordinate is at most $4+2\xi$ and some ordinary agent always scores at least $-4$.

If all of $C_{j,r}$ had coordinates below $x_j-2\xi$, none could receive a large chore. Each would need at least $1/2$ unit of signal mass by \Cref{many:capacity}. Yet all blocks $(i,j,r)$ together have mass at most $3\gamma G\eta$, by the slope bounds. This is less than $|C_{j,r}|/2=R\eta/16$.
\end{proof}

\paragraph{Every ordinary agent is close to her group maximum.}
The personal and common blocks have total mass at least $dG(1+9\gamma)$. Collectors take none, and comparison agents take at most $3T$. Therefore some ordinary agent has trimmed cost at least
\[
                   1+9\gamma-3T/(dG)-k\mu > 1+8\gamma .
\]
Now consider $U\in A_i$ with $x_U<x_i-2\xi$. A member attaining $x_i$ beats her by more than $2\xi$ on every chore except her own personal block. Thus she holds at most that block, worth at most $1+4\gamma$ to the preceding observer. This contradicts $(1+\delta)$-EF$k$. We have proved
\begin{equation}\label{many:close}
             x_U\ge x_i-2\xi\qquad (U\in A_i).
\end{equation}
In particular, no ordinary agent can receive another member's personal chores within her group.

\paragraph{Two bounds for each group.}
Group $i$ owns its personal and common blocks and the signal blocks $(i,j,r)$. Write $f_i=f_i(x)$. A transfer assigns a tiny chore to an ordinary agent outside its group. A transfer from $b$ to $a$ requires
\[
                     x_a-4\ge x_b-4\xi
\]
by \Cref{many:close,many:eq:scores}. No group can both send and receive.

\begin{lemma}\label{many:loads}
If group $i$ sends no transfer, some agent $U$ in $A_i$ satisfies
\[
                 c_U^{-k}(X_U)\ge 1+\gamma(f_i-7\eta).
\]
If group $j$ receives no transfer, let $D_j$ be the members of $A_j$ with no large chore. For any observer $V$ whose penalty on all personal chores of $j$ is at most $z$, where $|z|\le5$,
\[
        \frac1{|D_j|}\sum_{U\in D_j} c_V(X_U)
               \le 1+\gamma(z+f_j+6\eta).
\]
\end{lemma}
\begin{proof}
On a signal block $(i,j,r)$ the best scores of $A_i$ and $C_{j,r}$ are $x_i$ and a number within $2\xi$ of $x_j+r$. Only these two sets and possible ordinary recipients of transfers can win. If $r>x_i-x_j+4\xi$, none of the block goes to $A_i$. If $r<x_i-x_j-4\xi$ and $i$ sends no transfer, all of it goes to $A_i$. By telescoping and the slope bound, the mass of group $i$'s own signal chores held in $A_i$, divided by $\gamma G$, is therefore at most $f_i-b_i+4\eta$, and at least $f_i-b_i-4\eta$ in the absence of outgoing transfers. Indeed, the grid uncertainty contributes at most $3(\eta+4\xi)<4\eta$.

If $i$ sends none, at most $3T$ units of personal and common chores can leave for comparison agents. Every tiny chore assigned to an ordinary agent costs her at least its nominal value, so each trimmed cost is at least the remaining tiny mass. Averaging after up to $k$ deletions gives a lower bound of
\[
       1-3T/G+\gamma(f_i-4\eta)-k\mu\ge 1+\gamma(f_i-7\eta).
\]
If $j$ receives none, then $D_j$ gets at most $|D_j|$ units of personal work by \Cref{many:close}. Also $|D_j|\ge G-dL$. Using the upper bound on signal mass together with the entire common block, we get an average of at most
\[
    1+\gamma z+
        (1+64\gamma)\gamma\frac{G}{G-dL}(f_j+4\eta)
           \le 1+\gamma(z+f_j+6\eta),
\]
using $dL/G<\eta/1000$, $f_j\le23$, and $\gamma\le\eta/2^{22}$.
\end{proof}

\paragraph{No transfers occur.}
Suppose a transfer goes from $b$ to $a$. Then $a$ sends none and $b$ receives none. Compare the observer in $a$ from \Cref{many:loads} toward $D_b$ with $z=4$. The average is below two, so the multiplicative error adds at most $2\delta$. Hence $f_a-f_b\le4+15\eta$. But $x_a-x_b\ge4-4\xi$ implies $R_a-R_b\ge3-4\xi-78\tau>2$ as in \Cref{lem:monotone-pairs}. Then \Cref{eq:cancel-pairs} gives $f_a-f_b>4-4\xi+2/d$, a contradiction.

\paragraph{Selecting a comparison agent.}
Fix distinct $i,j$. Take the first grid point $t$ strictly above $x_i-x_j+6\xi$. It exists and satisfies $t\le x_i-x_j+2\eta$. By \Cref{many:weights}, the score of $F=F_{ijt}$ on any personal chore of $j$ is
\[
         x_F-t\le x_i+2\xi-t<x_j-4\xi.
\]
The owner scores at least $x_j-2\xi$ by \Cref{many:close}, excluding $F$. Since $F$ cannot win at penalty $64$, her entire bundle comes from the common block of $i$. She and every member of $A_i$ value that bundle at $s_F$.

\paragraph{Decoding.}
Apply the first part of \Cref{many:loads} to $i$ and compare the resulting agent toward $F$. Then apply the second part to $j$ and compare $F$ toward $D_j$ with $z=t$. This yields
\begin{align*}
      1+\gamma(f_i-7\eta)&\le (1+\delta)s_F,\\
      s_F-k\mu &\le (1+\delta)\big[1+\gamma(t+f_j+6\eta)\big].
\end{align*}
The first inequality gives $s_F\ge1+\gamma(f_i-11\eta)$ since $1+\gamma(f_i-7\eta)<2$ and $(1+\delta)^{-1}\ge1-\delta$. The second gives $s_F\le1+\gamma(t+f_j+11\eta)$ since the bracket is below two and $k\mu\le\delta$. Therefore
\[
      f_i-f_j\le t+22\eta\le x_i-x_j+24\eta .
\]
This proves \Cref{eq:goal-pairs}. The decoder computes the coordinates by \Cref{many:scores} and uses the rounding rule of \Cref{sec:equations}. It requires only the allocation.

\paragraph{Growing deletion budgets.}
The construction has
\[
 T=\Theta(d^3),\qquad \delta^{-1}=\Theta(kd^5),\qquad
 G=\Theta(kd^8),\qquad R=\Theta(d^5),\qquad \mu^{-1}=\Theta(k^2d^6).
\]
The total tiny mass is between $dG$ and $(1+23\gamma)dG$. Consequently
\begin{equation}\label{many:eq:size}
        n=\Theta(kd^9),\qquad m=\Theta(k^3d^{15}).
\end{equation}
All denominators divide a common polynomial in $d,k$, by the formulas for $\gamma,\delta,\mu$ and the grid. Uniform scaling yields positive integers polynomially bounded in $n$. Also $n\delta\ge1$, so our proof covers $(1+1/n)$-EF$k$.

For a prescribed function $k(n,m)$ in \Cref{prop:many}, use an internal deletion budget $K=d^s$ in place of $k$ throughout the construction, where $s$ is a sufficiently large fixed integer. By \Cref{many:eq:size}, $n^{1-\varepsilon}/K=O(d^{9(1-\varepsilon)-s\varepsilon})$ and $m^{1/3-\varepsilon}/K=O(d^{15(1/3-\varepsilon)-3s\varepsilon})$. Both tend to zero for large enough $s$. Thus the prescribed budget is at most $K$ for sufficiently large inputs, and any valid answer satisfies the weaker requirement used in the proof. Finitely many smaller circuits can be solved directly. The instance size is polynomial in the circuit size.

Membership follows from \Cref{sec:membership}, completing the proof of \Cref{prop:many}.

\subsection{Hardness with nearly identical costs}\label{sec:near}
We prove \Cref{prop:near} with a construction that will also give hardness for goods with copies. We therefore let each chore be performed by $q\ge1$ distinct agents, where $q$ is a parameter of the construction. An allocation assigns every chore to a set of $q$ agents, and a fractional allocation $y$ satisfies $0\le y_{ig}\le1$ and $\sum_iy_{ig}=q$ for every chore $g$; costs and fPO are defined as before, and $q=1$ is the model of \Cref{sec:results}. By the argument in \Cref{sec:prelim}, an allocation is fPO if and only if there are positive weights $w$ such that every chore $g$ is assigned to $q$ agents minimizing $w_ic_{ig}$, with arbitrary choices at ties. Such weights can be recovered by linear programming, requiring $w_i\ge1$ and comparing each assigned agent with each unassigned agent on every chore.

Every cost in the construction will be at most $1+16\gamma$ before the final scaling, for a small parameter $\gamma$ chosen below. Hence for $q=1$, deleting one chore saves an agent at most $1+16\gamma$, and every EF1 allocation $Y$ satisfies $c_U(Y_U)-c_U(Y_V)\le1+16\gamma$ for all agents $U,V$. We decode the circuit from fPO and this inequality alone. The inequality lets an agent ignore one large chore in a comparison, so we repeat each comparison across many large chores. The hard comparisons involve an agent with $K+1$ large chores and another with $K$. The former has cost one for each of her large chores and cost $1+\gamma t$ for each of the latter's. The information we need is in the difference $K\gamma t$, whereas the slack in the inequality exceeds the cost of one large chore by only $16\gamma$, and we make $K$ large enough that this excess becomes negligible. We also need all $K$ large chores in the comparison to give the \emph{same} information. We accomplish this by introducing a separate agent for each threshold $t$. A small adjustment to her private cost forces her to receive $K+1$ large chores on the side of the threshold where we use her comparison.

We use the circuit equations in \Cref{sec:equations} with $B=8$. In particular, $1\le b_i\le f_i(x)\le15$. The functions $f_i$ and constants $b_i$ in this subsection and in \Cref{sec:copies} always use this offset. We give the construction whenever $n/q$ is sufficiently large.

Let $K=16/\eta$. For each ordered pair $i\ne j$ and each $t\in\{-4,-4+\eta,\ldots,4,4+\eta\}$, create a comparison agent $F_{ijt}$. Let $T$ be their total number. All remaining agents are divided into $d$ groups, each with size $G_i\ge 8q(K+1)(T+1)$. Each group has an agent $C_i$. In group zero designate $q-1$ additional agents as helpers. All other group members are ordinary. The construction works whenever $n\ge qP(d)$ for $P(d)=T+8d(K+1)(T+1)$. Choose a positive rational $\gamma\le\eta/(2^{16} nK)$ and put $s=K\gamma$. For the closeness guarantee we also impose $256\gamma\le n^{-c}/2$. We take the smallest applicable upper bound.

\paragraph{Large chores.}
There are $L_i=\lfloor(K+1/2)G_i/q\rfloor$ large chores of type $i$. Each member of group $i$ has cost one on type $i$ and $1+4\gamma$ on the other types. Agent $F_{ijt}$ has cost one on type $i$, $1+\gamma t$ on type $j$, and $1+16\gamma$ elsewhere.

\paragraph{Small chores.}
For the following construction, an ordinary agent of group $i$ and any $F_{ijt}$ use row $i$. Set $e_U=0$ for ordinary agents and $e_U=-12\eta$ for comparison agents. Each such agent $U$ has a private chore of cost $s(b_i+e_U)$, and $C_i$ has a private chore of cost $20s$. Other agents pay $1+64\gamma$ times the designated cost. Positivity follows from $b_i\ge 8-4-5/d$ and $d\ge2$.

For each agent $U$ using row $i$, each $j\ne i$, and each grid point $r=-4+\ell\eta$ for $\ell=1,\ldots,8/\eta$, create a small chore of nominal cost
\[
             a=s\big(\phi_{ij}(r)-\phi_{ij}(r-\eta)\big).
\]
Its costs to $U$, $C_j$ and everyone else are respectively $a$, $a(1-\gamma r)$ and $a(1+64\gamma)$. On every small chore, including private chores, override the helpers' costs to be $1-128\gamma$ times the nominal cost (the designated cost for a private chore). All small chores together cost any agent at most $40ns<1/1000$.

\paragraph{Encoding size.}
All lists have polynomial length. Slopes are multiples of $\tau/d$ and all breakpoints are grid points. The numbers have a common polynomially bounded denominator, as we always choose $\gamma$ with polynomially bounded denominator. Uniform scaling gives positive polynomially bounded integers.

\paragraph{Reading the weights.}
The next lemma is the decoding statement for both chores and goods with copies. We prove it in two steps. We first determine the possible weights and then use the deletion bound to compare the resulting coordinates.

\begin{lemma}\label{copies:decode}
For the constructed instance, a solution to the input circuit can be recovered in polynomial time from any fPO allocation $Y$ satisfying
\begin{equation}\label{copies:budget}
        c_U(Y_U)-c_U(Y_V)\le 1+16\gamma\qquad\text{for all }U,V.
\end{equation}
\end{lemma}
For $q=1$ the inequality follows from EF1, as explained above, and for goods with copies it follows from \Cref{copies:weak}. We first show how to recover a single weight for each group.

\begin{lemma}\label{copies:weight}
Every agent has $K$ or $K+1$ large chores. The members of group $i$ have the same weight $w_i$. After normalizing $\max_i w_i=1$, we have $w_i=1/(1+\gamma x_i)$ with $x_i\in[0,4]$. A group member can receive a large chore from a different group only if the receiving and sending coordinates are $4$ and $0$, respectively.
\end{lemma}
\begin{proof}
The number $q\sum_i L_i$ of assignments of large chores lies strictly between $Kn$ and $(K+1)n$. Indeed, before rounding down it is $(K+1/2)(n-T)$, the loss is less than $dq$, and $(n-T)/2>KT+dq$ by the group size bound. If the minimum and maximum counts differ by at least two, the minimum $h$ is at most $K$ and the difference in costs as seen by the maximum holder is at least
\[
        (h+2)(1-4\gamma)-h(1+16\gamma)-1/20>1+16\gamma.
\]
This contradicts \Cref{copies:budget}.

Within a group, every member of weight below the group maximum must receive every large chore received by any maximum-weight member, since they have identical large costs. There are thus at most $q-1$ such lower-weight members. But the remaining members jointly receive at least $(G_i-q+1)K/q>K+1$ distinct large chores, ruling out even one lower-weight member. Comparing a large winner in a maximum-weight group with the $q$ or more members of a minimum-weight group gives $\max_i w_i/\min_i w_i\le1+4\gamma$. A foreign winner must overcome this entire factor, proving the last claim.
\end{proof}

A large chore of type $i$ has $q$-th lowest weighted cost exactly $w_i$. Every group offers at least $w_i$ by \Cref{copies:weight}, and group $i$ has at least $q$ members. If any comparison agent offered less, each of the $L_i>(K+1)T$ chores of type $i$ would be assigned to a comparison agent, exceeding their combined capacity. In particular,
\begin{equation}\label{copies:Fweight}
       w_{F_{ijt}}=\max\left\{w_i,\frac{w_j}{1+\gamma t}\right\}.
\end{equation}
To see this, her weight is at least each term and she must attain a minimum on some large type. No third type is possible since $w_i(1+16\gamma)>1$. This also gives a ratio of at most $(1+4\gamma)/(1-4\gamma)$ between any two agents' weights.

\begin{lemma}\label{copies:small}
If $U$ uses row $i$ and has weight $w_i$, her small bundle $Y_U^s$ satisfies
\[
  f_i(x)+e_U-4\eta\ \le\ c_U(Y_U^s)/s,
  \qquad c_V(Y_U^s)/s\ \le\ f_i(x)+e_U+5\eta
\]
for every observer $V$.
\end{lemma}
\begin{proof}
The weight ratio bound forces all $q-1$ helpers to receive every small chore. The remaining assignment goes to the designated agent for private chores and to one of the two indicated agents otherwise. Agent $U$ weakly beats $C_j$ exactly when $r\le(x_i-x_j)/(1+\gamma x_i)$. The won prefix ends within $\eta$ of this cutoff, allowing either winner at equality. The cutoff is within $16\gamma$ of $x_i-x_j$. By the slope bound in \Cref{lem:monotone-pairs} the total error is at most $3(\eta+16\gamma)<4\eta$. Valuation by any other observer increases the normalized cost by at most $16\cdot 80\gamma<\eta$.
\end{proof}

\paragraph{Large chores stay in their groups.}
Say that group $i$ sends a large chore if a member of a different group receives one of type $i$, and that it receives a foreign chore if a member receives one of a different type. Comparison agents do not count in these definitions.

If a group sends none, its members have at least $qL_i-(K+1)T>KG_i+q$ large chores, so some ordinary member has $K+1$. If it receives none, its members have at most $qL_i\le(K+1/2)G_i$, so some ordinary member has $K$, all of the home type.

\begin{lemma}\label{copies:home}
No group sends a large chore.
\end{lemma}
\begin{proof}
Otherwise let $a$ receive from $b$. Then $x_a=4$, $x_b=0$, group $a$ sends none, and group $b$ receives none. Choose an ordinary member of $a$ with $K+1$ and one of $b$ with $K$. The first sees her own large chores at cost at least one each and the second agent's at $1+4\gamma$ each. By \Cref{copies:budget,copies:small},
\[
 K+1+s(f_a-4\eta)\le K(1+4\gamma)+s(f_b+5\eta)+1+16\gamma.
\]
Since $16\gamma/s=\eta$, this implies $f_a-f_b\le4+10\eta$, contradicting \Cref{eq:cancel-pairs,lem:monotone-pairs}.
\end{proof}

\begin{proof}[Completion of the proof of \Cref{copies:decode}]
Fix $i\ne j$. Take the first grid point $t$ strictly above $(x_i-x_j)/(1+\gamma x_j)$. This point exists and $t\le x_i-x_j+2\eta$. By \Cref{copies:Fweight}, $F=F_{ijt}$ has weight $w_i$ and every large chore she receives is of type $i$.

We claim that $F$ has $K+1$ large chores. Otherwise, by \Cref{copies:home} an ordinary member of group $i$ with $K+1$ sees all large chores in these two bundles at cost one. Comparing toward $F$ in \Cref{copies:budget} gives
\[
    K+1+s(f_i-4\eta)\le K+s(f_i-12\eta+5\eta)+1+16\gamma,
\]
which is impossible since $16\gamma=s\eta$. This is the purpose of the private cost adjustment.

Now compare $F$ toward an ordinary member of group $j$ with $K$ large chores. By \Cref{copies:home} all $K$ are of type $j$, so \Cref{copies:budget} yields
\[
   K+1+s(f_i-16\eta)
     \le K(1+\gamma t)+s(f_j+5\eta)+1+16\gamma.
\]
It follows that $f_i-f_j\le t+22\eta\le x_i-x_j+24\eta$. This proves \Cref{eq:goal-pairs} and hence decodes the circuit by the argument of \Cref{sec:equations}. The decoder uses only the allocation, since it can recover supporting weights by linear programming.
\end{proof}

\begin{proof}[Proof of \Cref{prop:near}]
Use the construction with $q=1$ and $n=P(d)$. By \Cref{copies:decode}, a solution to the circuit can be recovered from any EF1 and fPO allocation, since EF1 implies \Cref{copies:budget}. For each large chore the costs lie in $[1-4\gamma,1+16\gamma]$. For each small chore they lie between $1-128\gamma$ and $1+64\gamma$ times its nominal cost. Choosing $\gamma\le n^{-c}/512$, as allowed above, gives the stated ratios and polynomially bounded positive integer costs after common scaling. Membership follows from \Cref{sec:membership}.
\end{proof}

\section{Exact Fractional Efficiency for Chores}\label{app:alternative}

We prove \Cref{thm:alternative}. For each agent, one of the two guarantees must hold against all other agents simultaneously. We use the notation and slot decomposition of \Cref{sec:slots}, with a different limit $b$.

After assigning the zero-cost chores as in \Cref{sec:prelim}, let $m$ denote the number remaining. If $m=0$ we are done. If $1\le m\le kn$, give each agent $\min\{k,m\}$ identical slots. Match all chores to distinct slots so as to minimize the product of their costs. By \Cref{lem:match} with $p_g=\min_i c_{ig}$, positive slot weights support the assignment. Give each agent the minimum weight of her slots. Every occupied slot already has this weight, since otherwise another slot of the same agent would have strictly smaller weighted cost for its chore. This gives fPO, and every agent has at most $k$ chores of positive cost to her, so EF$k$ holds. We henceforth take $m>kn$.

We handle two agents in \Cref{sec:boundary}. Take $n\ge3$. For $0<\eta<1/4$ and $m(1+\eta)b>n$, use the unit-target algorithm of \citet{Mur26} with limit $(1+\eta)b$ and error $\eta/2$. Divide prices and payments by $1+\eta$. Then $1-2\eta\le e_i<1$, and \Cref{eq:normal,eq-finite-range,eq-finite-tail} hold. The strict upper bound $e_i<1$ is used below.

Call a chore \emph{large} if $p_g>b$, and write $z_i=\sum_{g:\,p_g>b} y_{ig}$. We will take $b=1/(k+a)$ for some $a\in(0,1)$ specified below, so that $z_i\le e_i/b<k+a$. Call agent $i$ \emph{heavy} if $z_i>k$ and \emph{light} otherwise. Large chores occupy the initial $z_i$ units. Every light agent receives at most $k$ large chores. Every heavy agent receives a large chore in each of her first $k$ slots, so $Q_i\ge kb$. Her probability of receiving an additional large chore equals $z_i-k<a$. Whenever nobody receives more than $k$ large chores, we have
\begin{equation}\label{eq-finite-recover}
        p^{-k}(X_i)=q^{-k}(X_i),\qquad p(X_j)\ge Q_j .
\end{equation}
We choose a matching from the computed list, except in the surplus case below where we construct a matching directly on supported edges.

\subsection{Choosing the earning limit}\label{sec:cap}

Throughout the proof use $\eta=1/(10^5m^5)$. First suppose $m\ge kn+2$ and set
\[
 a=\frac{1}{n-1},\qquad b=\frac{1}{k+a},\qquad
 D=1-(1-a)b=\frac{(k-1)(n-1)+2}{k(n-1)+1}.
\]
This choice makes the product $(n-1)a$ exactly one. It will suffice to protect $n-1$ agents against bad outcomes of probability strictly below $a$. The cap is feasible since $n(k+a)\le kn+2$. Every proper set $S$ of agents can support at most $k|S|$ large chores whose positive fractions lie entirely in $S$. Indeed, for nonempty $S$ their number is at most $\sum_{i\in S}z_i<k|S|+1$. The total number of large chores is at most $kn+1$, since it is an integer strictly below $n(k+a)$.

\paragraph{One surplus large chore.}
If there are $kn+1$ large chores, put aside a cheapest one, of price $h$. Assign the other $kn$ to give each agent exactly $k$, using positive fractional edges. This is Hall's theorem with $k$ copies of each agent, by the preceding proper-set bound. Give the reserved chore to any supported agent and assign all remaining chores on supported edges. The total price of the small chores is
\[
   \sum_i e_i-(kn+1)b<n-(kn+1)b=ab .
\]
Every bundle has price at least $kh$, while after $k$ deletions every bundle has price at most $h+ab$. For $k\ge2$ this is at most $kh$. For $k=1$ the factor is at most $1+a\le n/2$.

\paragraph{At most $kn$ large chores.}
Assume henceforth that the number of large chores is at most $kn$. Since $\sum_i z_i\le kn$, there is a light agent. Put $T=D-2\eta$ and observe that $D=1/\alpha_{n,k}$ and $kb=1-ab\ge D$. A heavy agent always receives at least $kb$ in payouts. Call an outcome bad for a heavy agent if she receives a $(k+1)$st large chore, and bad for a light agent if $Q_i<T$. The probability of each event is strictly less than $a$, by the slot construction and \Cref{eq-finite-tail}. Thus we can avoid any $n-1$ specified events.

Write $r_i$ for the number of large chores assigned to $i$. When all $r_i\le k$, the two cases we will use are
\begin{align}
 r_i\le1 &\ \Longrightarrow\ p^{-1}(X_i)=q^{-1}(X_i)\le L_i,\label{eq:one-large}\\
 2\le r_i\le k &\ \Longrightarrow\ p^{-k}(X_i)\le q^{-1}(X_i)-b\le L_i-b.\label{eq:two-large}
\end{align}
The second inequality uses the fact that both of the two largest payouts are $b$. We first handle an endpoint case common to all $k$. It is the only case where the small error in the equilibrium could affect the first of the two guarantees.

\subsection{A lower endpoint close to one}\label{sec:endpoint}

Suppose $L_i>1-n\eta$ for some $i$. Then $Q_i\ge D$ because $1-D=(1-a)b$ and $b>1/m$. If $i$ is heavy, the first $k$ slots have payout $b$ and the next slot has minimum at most $1-kb=ab$. If she receives a $(k+1)$st large chore, that slot pays $b$. Consequently
\[
 \Pr[r_i>k]\,(1-a)b\le e_i-L_i<n\eta.
\]
Thus we can protect $i$ at a probability cost of at most $2n\eta/b$, including when she is light. If all other agents are heavy, $i$ is light. Avoid the $n-1$ heavy events. Everyone then receives at least $D$, so \Cref{eq:one-large,eq:two-large} suffice since $1-b\le D$.

Otherwise choose a light agent $v\ne i$. For agents other than $i,v$, exclude an extra large chore if heavy and require $Q_j\ge D$ if light. By \Cref{eq-finite-tail} with $a+2\eta/b$, each failure has probability at most $a+2\eta/b$. Set $\delta=1/(100m^3)$ and $s=\delta/n$.

\paragraph{If $L_v\ge D-s$.}
In place of a lower bound on $Q_v$ require $q^{-1}(X_j)\le1-\delta$ for every $j$. Indeed $\delta D\ge s$ since $D\ge 1/n$, and $D-s\ge1-b$ since $ab\ge s$. Thus \Cref{eq:one-large} gives the first guarantee with factor $1/D$, and \Cref{eq:two-large} gives exact EF$k$ for the other agents.

To bound the probability of failure, $q^{-1}(X_j)>1-\delta$ implies $L_j>1-\delta$ and
\[
 Q_j\ge\frac{m}{m-1}q^{-1}(X_j)>\frac{m}{m-1}(1-\delta)>1+\frac1{2m}.
\]
For any $j$ with $L_j>1-\delta$, the nonnegative random variable $Q_j-L_j$ has mean at most $\delta$. By Markov's inequality the probability that any of the trimmed payouts exceeds $1-\delta$ is at most $2mn\delta$. The total probability of failure is at most
\[
 2n\eta/b+(n-2)(a+2\eta/b)+2mn\delta<1,
\]
since $(n-2)a=1-a$ and the remaining terms sum to less than $a$.

\paragraph{If $L_v<D-s$.}
Now require $Q_v\ge D$. Using $U_v\le D-s+b$ and $\mathbb E Q_v\ge1-2\eta$ gives
\[
 \Pr[Q_v<D]\le\frac{ab-s+2\eta}{b-s}
 =a-\frac{(1-a)s-2\eta}{b-s}\le a-s/3.
\]
Here $a\le1/2$ and $2\eta\le s/6$. The total probability of failure is at most
\[
 2n\eta/b+(n-2)(a+2\eta/b)+a-s/3<1,
\]
using $n/b\le m$ and $4m\eta<s/3$. Everyone now receives at least $D$, and the two guarantees follow as before.

\subsection{All lower endpoints at most \texorpdfstring{$1-n\eta$}{1 minus n eta}}

Choose a light agent $u$ maximizing $L_u$ among light agents. Avoid the bad events for the other $n-1$ agents. We have $r_i\le k$ for everyone and
\[
 p(X_j)\ge T\quad(j\ne u),\qquad p(X_j)\ge L_j\ge1-b-2\eta\quad(j\in N).
\]
Also $L_i\le1-n\eta\le T/D$ since $D\ge2/n$.

\paragraph{At least two deletions.}
For $k\ge2$, an agent with $r_i\le1$ must be light, since heavy agents receive at least $k$ large chores. Hence $p^{-1}(X_i)\le L_i\le L_u\le p(X_u)$ and $p^{-1}(X_i)\le T/D$ handles all other comparisons. An agent with $r_i\ge2$ has
\[
 p^{-k}(X_i)\le L_i-b\le1-b-n\eta\le\min_j p(X_j).
\]
This is the per-agent alternative.

\paragraph{One deletion.}
Here $a=1/(n-1)$, $b=(n-1)/n$ and $T=2/n-2\eta$. The desired factor is $n/2$. Write $H$ and $\ell$ for the numbers of heavy and light agents. If $\ell=1$, there are $n$ large chores, since $n-1$ heavy agents have total large fraction greater than $n-1$. A matching avoiding the $n-1$ heavy events gives each agent one large chore. Every bundle then has price at least $b$ and $1/b\le n/2$. Henceforth $\ell\ge2$.

Every light agent has $p^{-1}(X_i)\le L_i\le L_u\le p(X_u)$. All comparisons toward $j\ne u$ hold with factor $1/D$. The remaining concern is that a heavy agent might envy $u$ by too much. If $L_u\ge T$ this is impossible. Suppose $L_u<T$.

The largest lower bound among the light agents determines how much we can improve their failure probabilities. Write
\[
 L_u=\frac{1+y}{n}-2\eta,\qquad 0\le y<1 .
\]
The lower bound on $y$ follows from $L_u\ge e_u-b$. For every light agent $j$, we have $U_j\le L_u+b=1-2\eta+y/n$. Using $\mathbb E Q_j\ge1-2\eta$ gives
\begin{equation}\label{eq-light-prob}
        \Pr[Q_j<T]\le f,\qquad
        f=\frac{y}{n-2+y}<a.
\end{equation}
Indeed, an outcome below $T$ loses at least $(n-2+y)/n$ relative to this upper bound, whereas the expected loss is at most $y/n$.

For a heavy agent $i$ the probability of a second large chore is $t_i=z_i-1<a$. Put $\Delta=\sum_{i\ \mathrm{heavy}}(a-t_i)$. The expected total payout from small chores assigned to heavy agents is
\[
   \sum_{i\ \mathrm{heavy}} (e_i-bz_i)
       \le \sum_{i\ \mathrm{heavy}} b(a-t_i)=b\Delta .
\]
For a heavy agent receiving just one large chore, the price after one deletion equals her payout from small chores. With no second large chore, for a comparison toward $u$ to fail, we would need $Q_u<T$ and a heavy agent with small payout exceeding $(n/2)L_u=(1+y-2n\eta)/2$. By~\Cref{eq-light-prob} and Markov's inequality the probability of this joint event is at most
\[
        \min\{f,C\Delta\},\qquad C=\frac{2(n-1)}{n(1+y-2n\eta)} .
\]
Consequently the probability of any failure is at most
\[
          Ha-\Delta+(\ell-1)f+\min\{f,C\Delta\}.
\]
If $C\le1$, this is strictly below $(H+\ell-1)a=1$ since $\ell\ge2$ and $f<a$. If $C>1$, then $\min\{f,C\Delta\}-\Delta\le f(1-1/C)$ and
\[
   \frac{f(1-1/C)}{a-f}
     =\frac{y(n-2-ny+2n^2\eta)}{2(n-2)(1-y)}
     \le \frac{y}{2}(1+2n^3\eta)<1\le\ell-1.
\]
Indeed, $C>1$ implies $1-y>2/n-2n\eta\ge1/n$ and $n-2-ny\le(n-2)(1-y)$. Again the probability of failure is strictly below one. Thus the computed list contains a matching satisfying the claim.

\subsection{Boundary cases}\label{sec:boundary}

\paragraph{Exactly $kn+1$ chores.}
Here use $a=1/n$ and $b=1/(k+a)$, so $mb=n$. Rule out the extra large chore at every heavy agent, which is possible by the same union bound. Each agent has fractional length at least $e_i/b\ge(1-2\eta)(k+1/n)>k$, using $m=kn+1$ and $2m\eta<1$. Her first $k$ slots are therefore full. Only one agent receives $k+1$ chores. By~\Cref{eq-finite-recover} every trimmed bundle has price at most $b$. Also $\sum_g(b-q_g)=n-\sum_i e_i\le2n\eta$, so every bundle has price at least $kb-2n\eta$. For $k\ge2$ this is at least $b$. For $k=1$ the factor is at most $b/(b-2n\eta)\le3/2\le n/2$.

\paragraph{At most two agents.}
For $n=1$ the assertion is immediate. For $n=2$ we use the ratio ordering and prefix transfers of the generalized adjusted winner procedure of \citet{ACIW22}, which gives EF1 and PO. Sort chores by nondecreasing $c_{1g}/c_{2g}$. Every prefix assigned to agent one and complementary suffix assigned to agent two is fPO by positive weighted costs. With at least one chore, take the shortest prefix $P\cup\{g\}$ such that agent two weakly prefers the remaining suffix $S$ to this prefix. If $c_1(P)\le c_1(S)$, the split is EF1. Otherwise the ordering implies $c_2(P)>c_2(S)$. Shorten the prefix to $P$. Now agent two can delete $g$, and the minimality of the original prefix gives $c_2(P)<c_2(S\cup\{g\})$. The ordering then gives $c_1(P)\le c_1(S\cup\{g\})$. This completes the proof of \Cref{thm:alternative}.

\section{A Lower Bound for Rounding an Arbitrary Equilibrium}\label{sec:caps}

The upper bound in \Cref{thm:alternative} uses a common earning limit. Could different earning limits for different chores, or unequal earning requirements, improve the factor? We extend the obstructions of \citet{GMQ25} to arbitrary choices of these parameters made before seeing the costs. Fix $n,m,k$, prescribe positive requirements $u_i$ and limits $z_g$, and consider an arbitrary exact earning-restricted equilibrium for these parameters.

For a cost matrix $c$ and prices $p>0$, call an edge $ig$ \emph{supported} if $c_{ig}/p_g=\min_h c_{ih}/p_h$. An equilibrium consists of prices and nonnegative payments $b_{ig}$ on supported edges satisfying
\[
   \sum_g b_{ig}=u_i\quad\text{for all }i,\qquad
   \sum_i b_{ig}=\min\{p_g,z_g\}\quad\text{for all }g.
\]
A rounding may use every supported edge, even when its payment is zero. Every such rounding is fractionally Pareto optimal, since scaling each agent's costs by the reciprocal of her minimum ratio makes her cost equal to price on supported edges and at least price everywhere else.

For fixed $n$ and $k$, take $m$ arbitrarily large and $\nu$ arbitrarily small. The lower bound approaches $\alpha_{n,k}$. Conversely, for $m\ge6(k(n-1)+1)$ the rounding proof of \Cref{thm:alternative} works for every exact equilibrium at the specified common cap $(1+\eta)b$ as well, since it satisfies the approximate equilibrium conditions used there. In particular, allowing different earnings and limits still gives a worst-case factor of at least $n/2$ for EF1 in the limit as $m$ grows. The parameters may depend on $n,m,k$ but must be chosen before seeing the costs. The lower bound leaves open algorithms that select an equilibrium using its rounding properties or change the supporting prices.

\begin{proof}[Proof of \Cref{prop:caps}]
Let $r=n-1$. The key number is $A=kr+1$. If $A$ expensive chores can pay out their limits entirely to $r$ agents, one of these agents must keep an expensive chore after $k$ deletions. Otherwise, many chores have large enough limits to construct the opposite obstruction. One agent receives only a small private bundle, while another receives many small chores of large total cost.

Order the limits so that $z_1\le\cdots\le z_m$. Write $U=\sum_i u_i$, $R=U-\min_i u_i$, and $H=\max_i u_i$. For each chore we specify its price and a nonempty set of eligible agents. Set its cost to its price for eligible agents and to $1+\nu$ times its price for everyone else. Each agent will receive positive payments on eligible chores, so eligibility coincides with support.

\paragraph{Case 1. The first $A$ limits sum to at most $R$.}
Exclude one minimum earner and make the first $A$ chores eligible for the other $r$ agents. Give these chores the same arbitrarily high price $P>\max_g z_g$. Split each payout among the $r$ agents in proportion to their requirements. No agent receives more than her requirement. Give all remaining chores positive prices at most their limits totaling $U-\sum_{g=1}^A z_g$. This is possible by feasibility, for example by taking the same fraction of each remaining limit. Make them eligible for everyone and split their payouts in proportion to the unfilled requirements.

Every supported allocation gives some agent at least $k+1$ of the first $A$ chores. Her cost after $k$ deletions is at least $P$, whereas she values the excluded agent's bundle at most $(1+\nu)U$. Taking $P$ sufficiently large proves the claim.

\paragraph{Case 2. The first $A$ limits sum to more than $R$.}
Every chore from index $A$ onward has limit greater than $R/A$. Choose a maximum earner as the observer and call the other $r$ agents workers. Put $B=A-(r-1)=(k-1)r+2$. From these high-limit chores choose
\begin{itemize}
 \item $r-1$ common chores eligible for all workers, each priced at $(U-H)/A$, and
 \item $\lceil Bu_i/R\rceil$ private chores for each worker $i$, with total price $Bu_i/A$ divided equally.
\end{itemize}
These prices are at most $R/A$. Split each common payout proportionally to the workers' requirements. Worker $i$ earns $(r-1)u_i/A+Bu_i/A=u_i$.

The private chores number at most $B(U-H)/R+r\le B+r$. Thus at least $m-(A-1)-(r-1)-(B+r)\ge m/2$ high-limit chores remain. Make all remaining chores private to the observer. Give the first $A-1$ chores sufficiently small positive prices within their limits and below $2H/m$. Divide the rest of $H$ equally among the remaining high-limit chores. Each price is at most $2H/m\le R/A$.

Some worker receives no common chore. Her bundle has price at most $BH/A$. The observer values this bundle at most $(1+\nu)BH/A$ and retains cost at least $H(1-2k/m)$ after $k$ deletions. Dividing proves the bound.
\end{proof}

\section{Membership for Goods with Arbitrary Multiplicities}\label{sec:copy-membership}

We give a direct argument, adapting the least-earner construction of \citet{MaharaChores}. We need to account for strict winners, ties with several copies remaining, and agents who may value very few types. We assume $n\ge2$, $m\ge1$, and scale to integer values in $[0,C]$ with $C\ge1$. The other cases are immediate.

\paragraph{Supporting prices.}
At positive weights $w$, give each type $g$ to the $k_g$ highest bidders $w_iv_{ig}$, breaking ties arbitrarily. This maximizes weighted welfare, ensuring fPO. Take $p_g$ to be the $k_g$-th largest bid. Winners bid at least $p_g$ and nonwinners bid at most $p_g$. For every $S\subseteq X_j$, cancelling the types common to $S$ and $X_i$ and applying these two inequalities to the remaining types gives $w_i(v_i(S)-v_i(X_i))\le p(S)-p(X_i)$. Hence, if $p(X_j)-p_{g^*}\le p(X_i)$ for a highest-price type $g^*$ of a nonempty bundle $X_j$, then $S=X_j\setminus\{g^*\}$ gives $v_i(X_j\setminus\{g^*\})\le v_i(X_i)$, and $i$ is EF1 toward $j$.

\paragraph{Obtaining a common price vector.}

At positive prices we will use the same forest argument as in \Cref{sec:membership}. A type may now have several winners whose bids strictly exceed its price. We will keep all such assignments fixed. For the remaining copies the only edges we need are those on which the witnesses disagree.
Some agents may value nothing. To avoid requiring positive spending from them, introduce a credit $b_i=\max\{0,w_i-L\}$, with $L=4mnC$, and set $U=3L$. Credits are used only in the proof. For a list of allocations $X^1,\ldots,X^n$, we seek common weights and prices such that
\begin{align}
 1\le w_i\le U,\qquad &0\le p_g\le 2UC,\qquad b_i=\max\{0,w_i-L\},\qquad \min_i w_i\le n,\label{copies:bounds}\\
 w_i v_{ig}&\ge p_g \quad (g\in X^r_i), \qquad
 w_i v_{ig}\le p_g \quad (g\notin X^r_i),\label{copies:support}\\
 b_r+p(X^r_r)&\le b_i+p(X^r_i)\qquad (i,r\in[n]).\label{copies:least}
\end{align}
Fixing which branch defines each credit and one index witnessing the minimum in \Cref{copies:bounds} gives a linear system. We allow any supporting prices satisfying \Cref{copies:support}.

\paragraph{Precision.}
There is a computable positive dyadic $\rho$ of polynomial bit length such that, for any list and any branch choices, feasibility with every inequality relaxed additively by $\rho$ implies exact feasibility. Indeed, minimize a common nonnegative relaxation, writing equalities as two inequalities and keeping the box bounds on weights and prices exact. The zero-relaxation claim only requires approximate points satisfying these boxes. If there are $D$ variables including the relaxation and coefficients and right-hand sides are integers of magnitude at most $B$, a positive optimum is at least $1/(D!B^D)$ by Cramer's rule. The bounds can be chosen uniformly from $n,m,C$. Take $\rho$ strictly below this quantity.

\paragraph{Avoiding tie cycles.}
Perturb positive entries upwards by at most $\rho/(4U)$, keeping zeros unchanged. Choose the perturbed values $v'$ so that on every simple agent--type cycle of positive entries, the two alternating products differ. Here is an explicit choice. Index entries by $a\in[nm]$ and multiply each positive entry by $1+2^a t$. The difference of the two products is a nonzero integer polynomial in $t$. If its constant term vanishes, its linear coefficient is nonzero by uniqueness of binary expansions. Each coefficient has magnitude at most $B'=2[C(1+2^{nm})]^n$. Choose a positive dyadic $t$ of polynomial bit length smaller than both $1/(4B')$ and $\rho/(4UC2^{nm})$. The lowest nonzero term then dominates the rest.

For any exact positive weights and prices, the graph of equalities $w_i v'_{ig}=p_g>0$ is a forest, since a cycle would equate its alternating products. Apply the same precision argument to $v'$ after clearing denominators, obtaining a second tolerance $\rho'$.

\paragraph{A finite Sperner reduction.}
Use the same cubical Sperner problem as in \Cref{sec:membership}. Map each vertex of the grid to a point $u$ of the unit simplex using the normalization from that proof. Put $w_i=1/\max\{u_i,1/U\}$. Some weight is at most $n$. Use the top $k_g$ rule and the $k_g$-th bids for $v'$, breaking ties by index. Label the point by an agent minimizing $b_i+p(X_i)$. An agent of weight at most $n$ has score at most $2mnC$, whereas $u_i=0$ gives credit $2L$. Thus every label lies in the support of $u$. As in \Cref{sec:membership}, this gives both boundary conditions on the cube.

Take a triangulation of mesh small enough that the weights at any two vertices in one simplex differ in maximum norm by at most $\rho'/(10mC+10)$. This requires only polynomially many bits, since the map to weights is $U^2$-Lipschitz. Indeed, the normalization giving $u$ is $n$-Lipschitz in maximum norm, so it suffices to use a dyadic grid spacing below $\rho'/((10mC+10)nU^2)$. At a fully labeled simplex let $X^r$ come from the vertex labeled $r$. Use the weights, credits, prices and branch choices at any one vertex. Prices are $2C$-Lipschitz in weights by the order statistic formula, and credits are $1$-Lipschitz. Consequently \Cref{copies:bounds,copies:support,copies:least} hold within $\rho'$ for $v'$. Solve the corresponding linear program exactly. At this solution every agent--type incidence that varies in the list is a tie. The positive ties form a forest. Replacing $v'$ by $v$ changes bids by at most $\rho/4$. A second linear program therefore recovers exact witnesses on the original instance.

\paragraph{Rounding the list.}
Write $h=\max_r(b_r+p(X^r_r))$ at the recovered prices. In a witness attaining this maximum every agent has score at least $h$. Moreover, $h\le mnC$, since an agent of weight at most $n$ has credit zero and pays at most $mnC$ in any witness.

Keep every assignment common to the entire list. For each type whose winners vary, discard the common winners from consideration. Its remaining demand is at most the number of its variable neighbors minus one, since each variable neighbor is absent in at least one witness. If the type has positive price, its variable edges belong to the forest just found. Indeed, a varying type with any positive-valued variable neighbor was priced positively in the perturbed solution. A type with only zero-valued variable neighbors has price zero in both solutions.

Root each nontrivial tree at an agent. Assign the residual copies of each positive-price type to distinct children of that type. Each agent receives at most one such additional good. Assign zero-price types as in any witness. In this allocation $Y$ every agent's score after deleting a highest-price good is at most $h$, since the common assignments of agent $i$ already occur in $X^i_i$.

Start with a maximizing witness $S$. While some $i$ has
\[
             b_i+p(S_i)-\max_{g\in S_i}p_g> h,
\]
there is a positive-price good in $S_i\setminus Y_i$, by monotonicity of the trimmed sum. Move its copy to an agent who has this type in $Y$ and lacks it in $S$. Such an agent exists because the two allocations use the same number of copies. The move respects support and preserves the lower bound $h$ on every score. Each move permanently resolves one disagreement, so there are at most $nm$ moves.

To finish, consider how an agent evaluates the final allocation $S$. At termination every bundle has price at most $h$ after deleting a highest-price type, even before taking credit into account. Every agent's price plus credit is at least $h$. For an observer with zero credit, her own bundle therefore costs at least $h$ at these prices. The price comparison at the start of \Cref{sec:copy-membership} proves EF1 toward every bundle. For an observer with positive credit, every type she lacks and values positively has price at least $w_i>L>h$. Each bundle contains at most one type of price greater than $h$, by the stopping condition. Deleting it if necessary leaves only types the observer already has or values at zero. This proves EF1 for all observers. Support gives fPO, which completes the proof of membership in \Cref{thm:copies}.

\section{A Strongly Polynomial Algorithm for Goods with Copies}\label{app:discount}

We prove the second part of \Cref{thm:copies-positive}. The calculation of the cutoffs in \Cref{sec:geometric} uses a precision that depends on the values. We now use the algorithm of \Cref{lem:quota-ceiling} repeatedly. We lower bids on types that an agent is sure to keep. An entry that is ever lowered will still be a strict winner at the end, so restoring the original values preserves the allocation's support.

\subsection{Choosing the discounts}

Set aside types as in \Cref{sec:ceiling}. Fix a rational $b=1+1/L>1$, for a positive integer $L=O(1+1/\delta)$ chosen so that $b^3/4\le1/4+\delta$. Let $T$ be the least integer with $b^T\ge4$. Begin with the positive real entries after the perturbation specified below, and include a private good of value one for each agent. Write $a_{ig}$ for a current entry, $w_i$ for the current ceiling weight, $u_{ig}=w_i a_{ig}$ for a bid, and $p_g$ for the $k_g$th largest bid on a real type $g$.

Run $T$ steps. At a step with $h$ steps left, including this step, divide by $b$ exactly those real entries for which
\begin{equation}\label{eq:rule}
 u_{ig}> b^{h+1}p_g .
\end{equation}
Make the changes simultaneously, then recompute the ceiling weights. Private entries never change.

\begin{lemma}\label{lem:discount-step}
In one step the new weights and cutoffs satisfy $w\le w'\le bw$ and $p\le p'\le bp$. Every entry discounted at least once is a strict winner at the end.
\end{lemma}
\begin{proof}
At the old weights, all changed bids remain strictly above the old cutoff. The compulsory sets are unchanged and no charge increases. Thus the old vector remains feasible and $w'\ge w$.

Let $R=\max_i w'_i/w_i$ and let $S$ be the agents attaining this maximum. The infinitesimal increase used in \Cref{lem:quota-round} identifies an agent $i\in S$ whose compulsory types after that increase have total old bid at least one. All these types are compulsory for $i$ at $w'$. Indeed, on an unchanged entry, agents in $S$ increase their bids by at most $R$ and agents outside $S$ by strictly less than $R$. Thus any rival beaten after the infinitesimal increase is still beaten. On a changed entry, agent $i$'s new bid is strictly above $R p_g$ and at most $k_g-1$ rivals had old bids above $p_g$. This proves the claim. The new total on those types is at least $R/b$, so \Cref{eq:ceiling} gives $R\le b$.

The cutoffs at the old weights were unchanged by the discounts. The weight bounds therefore imply the cutoff bounds. Immediately after a discount the ratio $u'_{ig}/p'_g$ is strictly greater than $b^{h-1}$. In each remaining step without a discount this ratio falls by at most a factor of $b$. Applying this observation from the last discount gives the result.
\end{proof}

\subsection{Accounting for the common types}

Use \Cref{lem:quota-round} at the final weights. For the rest of the proof $u_{ig}$ and $p_g$ are the final bids and cutoffs. Let $s_{ig}$ be the cumulative discount factor, so $s_{ig}u_{ig}$ is the bid at the final weight for the initial perturbed value. By \Cref{lem:discount-step} restoring every discounted entry only increases winning bids. In particular a losing bidder has $s_{ig}=1$.

If $i,g$ was discounted at every step, $s_{ig}\ge4$. Otherwise let $h$ be the number of steps left at the start of its last step without a discount. At the end of this step its bid-to-cutoff ratio was at most $b^{h+2}$ by \Cref{eq:rule,lem:discount-step}. All $h-1$ later steps discounted the entry. Its bid could therefore never increase, while the cutoff could never decrease. Since $s_{ig}\ge b^{h-1}$,
\begin{equation}\label{eq:last-discount}
 u_{ig}/p_g\le b^3 s_{ig}.
\end{equation}

For now include the private goods. Fix $i\ne j$ and let $S$ be the bundle of $j$ after the deletion in \Cref{lem:quota-round}. On $S\setminus X_i$, the restored bid of $i$ is at most the final bid of $j$, since $i$ is a loser. On $X_i\setminus S$ the restored bid of $i$ is at least her final bid. Subtracting as in \Cref{sec:geometric} and using the bounds of \Cref{lem:quota-round}, we obtain
\[
 \sum_{g\in S}s_{ig}u_{ig}-\sum_{g\in X_i}s_{ig}u_{ig}
 \le\sum_{g\in S\cap X_i}(u_{ig}-u_{jg}) .
\]
A private good is never shared. For a shared type abbreviate $u=u_{ig}$ and $s=s_{ig}$. If the entry was always discounted, $u-u_{jg}\le u\le su/4$. Otherwise $u_{jg}\ge p_g$ and \Cref{eq:last-discount} give
\[
 u-u_{jg}\le su\left(\frac1s-\frac1{b^3s^2}\right)\le \frac{b^3}{4}su,
\]
where the last inequality follows by completing the square in $1/s$. Dividing by $w_i$ gives $(1+b^3/4)$-EF1 on the initial perturbed values.

\subsection{Ties, precision and running time}

Put $\alpha_0=1+b^3/4$ and let $Q$ be a positive integer with $Q\alpha_0$ integral. Clear denominators in the original input by a common product, then multiply by $8Q$. A violated $\alpha_0$-EF1 inequality on the real items has gap at least eight. Let $C$ bound the resulting positive integers. Before the first step multiply each positive real entry by $1+\xi^{j(i,g)}$, with distinct exponents in $[nm]$ and
\[
 \xi=\frac{1}{100(n+m+1)^2(C+1)^{2n+2}(L+1)^{4n(T+1)}}.
\]
The total change to a real bundle in any row before discounting is less than one. For any sequence of discounts, the two alternating products on a simple cycle, before the perturbation factors, have common denominator dividing $(L+1)^{nT}$. Thus a nonzero gap is at least $(L+1)^{-nT}$. Perturbing changes each product by at most $C^n((1+\xi)^n-1)$, less than a quarter of this gap. For an equality, the least exponent on the cycle breaks the tie as in \Cref{sec:geometric}. Hence the final contested graph is a forest. The same gap argument with no discounts preserves strict product comparisons along directed agent cycles, including cycles using a type more than once.

Discard the private goods. The observer loses at most one unit of private value and less than one unit of perturbation value. Her valuation of the compared bundle can only decrease, with no real deletion needed if the deleted good was private. Since $\alpha_0\le3$, the error is less than eight. The integer gap gives $\alpha_0$-EF1 for the original data. Restoring the discounted entries preserves support for the perturbed values by \Cref{lem:discount-step}. The directed cycle argument in \Cref{sec:geometric} now gives exact fPO for the original values.

There are $T=O(L)$ steps. The exponents in the perturbation, the number of calls to \Cref{lem:quota-ceiling} and the arithmetic work outside those calls are polynomial in $n,m,1/\delta$ for $0<\delta\le1$. Each call uses the original perturbed entries times powers of $1/b$ of exponent at most $T$. We never feed computed weights into the entries for the next call. All intermediate bit lengths are polynomial in the input length for fixed $\delta$. This completes the proof of \Cref{thm:copies-positive}.

\end{document}